\documentclass[a4paper,11pt]{article}
\usepackage{jheppub}
\usepackage{lineno}
\usepackage{graphicx}
\usepackage{tikz}
\usepackage{placeins}
\usepackage{amsmath}
\usepackage{bm}
\usepackage{dsfont}

\newcommand{\dif}{\mathrm{d}}

\title{\boldmath Canonical Differential Equations for Master Coefficients of Feynman Integrals}

\author{Bang Sheng Tang,}
\author{Li Lin Yang}

\affiliation{ Zhejiang Institute of Modern Physics, School of Physics, Zhejiang University, Hangzhou 310027,
China }

\emailAdd{12445049@zju.edu.cn}
\emailAdd{yanglilin@zju.edu.cn}

\abstract{The analytic evaluation of multi-loop Feynman integrals with several kinematic scales remains a major challenge in precision calculations of scattering amplitudes.
The standard approach based on canonical differential equations requires a transformation to $\epsilon$-form valid for generic $\epsilon$, although only finitely many Laurent coefficients of the master integrals are needed in a given calculation.
We propose to construct canonical differential equations directly for the Laurent coefficients needed in the amplitude.
Before canonicalization, we exploit the differential equations and the boundary conditions to uncover hidden relations among these coefficients, thereby reducing them to a smaller set of \emph{master coefficients}.
The freedom to combine coefficients from different Laurent orders and to choose a basis independently at each order allows us to construct canonical differential equations without finding a canonical basis of master integrals at generic $\epsilon$.
We demonstrate the applicability of our approach to multi-loop, multi-scale problems relevant for precision phenomenology.}


\begin{document}
\maketitle

\section{Introduction}
\label{sec:1}
Precision measurements at high-energy colliders call for increasingly accurate theoretical predictions for scattering processes.
An essential ingredient of these predictions is the calculation of higher-order corrections to scattering amplitudes.
A standard approach is to reduce the large number of integrals appearing in a scattering amplitude to a set of master integrals (MIs) using integration-by-parts (IBP) identities~\cite{Chetyrkin:1981qh, Laporta:2000dsw}.
The MIs can then be evaluated by solving differential equations (DEs) in the kinematic variables~\cite{Kotikov:1990kg, Remiddi:1997ny, Gehrmann:1999as}.
For integrals expressible in terms of multiple polylogarithms (MPLs)~\cite{Goncharov:2001iea, Duhr:2019tlz}, the calculation simplifies considerably if one can find a canonical basis of MIs~\cite{Henn:2013pwa}.
In such a basis the dependence of the DEs on the dimensional regulator $\epsilon=(4-d)/2$ factorizes, and the solution at each order in $\epsilon$ follows by iterated integration.

Much effort has gone into the construction of canonical bases.
One approach is to identify candidate MIs directly at the integrand level, before deriving the DEs.
For instance, one can search for numerators such that the corresponding integrands admit $\dif\log$ representations with constant leading singularities, as implemented in \texttt{DlogBasis}~\cite{Henn:2020lye}.
The use of Baikov representations and intersection theory allows one to carry out such constructions in $d$ dimensions~\cite{Chen:2020uyk, Chen:2022lzr}.

Alternatively, one can start from the DEs in a given basis and look for a transformation to $\epsilon$-form.
For systems in one variable, the algorithm of Ref.~\cite{Lee:2014ioa} proceeds by reducing the DEs to Fuchsian form, normalizing the eigenvalues of the residues and finally factoring out $\epsilon$.
The packages \texttt{epsilon}~\cite{Prausa:2017ltv}, \texttt{Fuchsia}~\cite{Gituliar:2017vzm} and \texttt{Libra}~\cite{Lee:2020zfb} provide tools for carrying out these steps.
A different approach, implemented in \texttt{CANONICA}~\cite{Meyer:2016slj,Meyer:2017joq}, uses a rational ansatz for the transformation matrix and applies also to systems in several variables.
In some cases a single integral of uniform transcendental weight suffices to determine a canonical basis.
This is the starting point of \texttt{INITIAL}~\cite{Dlapa:2020cwj}, which requires that the integral and its derivatives span the system.
More recently, an agent-assisted approach has been proposed in the \texttt{CANON} framework~\cite{Jian:2026ugp}.
The agent selects and combines different methods and refines candidate bases using checks performed by independent programs.

Despite this progress, finding a canonical basis for a complicated multi-scale problem can still require considerable effort, even with the aid of automated tools.
One of the difficulties is that the transformation to $\epsilon$-form must be valid for generic $\epsilon$.
In practice, however, we often need much less information about the MIs.
Suppose, for example, that we are interested in the finite part of the amplitude.
An MI whose coefficient has a double pole in $\epsilon$ is needed through $\epsilon^2$, whereas only the pole terms of an MI contribute if its coefficient vanishes at $\epsilon=0$~\cite{Chetyrkin:2006dh}.
Can we simplify the calculation by working directly with the Laurent coefficients needed for the amplitude?

A further motivation comes from the observation that MIs which are independent at generic $d$ can have linearly dependent Laurent coefficients.
For example, if a linear combination of divergent integrals is finite, its pole terms must cancel.
Such cancellations have been used systematically to reduce $\epsilon$-expanded Feynman integrals in Ref.~\cite{Ma:2025mog}.
The DEs and the boundary conditions together determine the MIs and hence all their Laurent coefficients.
It is natural to ask whether we can identify such relations directly from the DEs and the boundary conditions, without a separate analysis of the singularity structure of the individual integrals.

In this paper we address these two questions.
We use the DEs and boundary conditions to reduce the required Laurent coefficients to a set of basis elements, which we call \emph{master coefficients} (MCs).
Building on earlier work on finite integrals~\cite{Caron-Huot:2014lda} and leading divergences~\cite{Henn:2022vqp}, we show how to construct canonical DEs for the MCs covering the poles, finite parts and higher orders in $\epsilon$ required in a given calculation.

In Section~\ref{sec:2} we discuss the reduction to MCs and in Section~\ref{sec:simplification} the construction of their canonical DEs.
We illustrate the method with four examples in Section~\ref{sec:4}.
These include a non-planar three-loop vertex family with massless internal lines and two external legs of equal virtuality, for which we extend the results of Ref.~\cite{Panzer:2014gra} for selected scalar integrals to integrals with numerator rank up to three.
We conclude in Section~\ref{sec:5}.

\section{Master coefficients and their differential equations}
\label{sec:2}

\subsection{Differential equations for the quasi master coefficients}

Let $\vec{M}$ denote a vector of MIs satisfying $\partial_x \vec{M} = A_x(\epsilon) \vec{M}$ for each kinematic variable $x$.
We assume that the MIs have been suitably chosen and normalized such that the diagonal blocks of the connection matrices are regular at $\epsilon=0$.
Expanding both sides in $\epsilon$ and equating coefficients gives
\begin{equation}
    \partial_x \vec{M}^{(n)} = \sum_r A_x^{(r)} \vec{M}^{(n-r)} \, ,
    \label{eq:quasi_expansion}
\end{equation}
where superscripts in parentheses denote Laurent coefficients and we suppress the kinematic dependence.
We call the entries of $\vec{M}^{(n)}$ the \emph{quasi master coefficients} (quasi-MCs) at order $\epsilon^n$.

The system~\eqref{eq:quasi_expansion} contains infinitely many Laurent orders.
To see which of them we need to keep, consider a set of target integrals $I_a$ whose IBP reductions are given by
\begin{equation}
    I_a = \sum_i T_{ai}(\epsilon) M_i(\epsilon) \, .
\end{equation}
Let $\nu(f)$ denote the lowest power of $\epsilon$ in the Laurent expansion of $f$, with $\nu(0)=+\infty$.
To compute all $I_a$ through $\epsilon^0$, we need $M_i$ through order $u_i=-\min_a\nu(T_{ai})$.
For example, a double pole in a reduction coefficient requires us to keep the corresponding MI through $\epsilon^2$.
In an amplitude calculation we can apply the same argument directly to the coefficients of the MIs in the amplitude.
In the examples of Section~\ref{sec:4}, we take as targets all top-sector integrals without dots and of numerator rank at most three.

At the lower end of the expansion we only need a bound on the order of the poles.
For the $L$-loop scalar integrals considered here we can start from the general bound of at most two powers of $1/\epsilon$ per loop~\cite{Binoth:2000ps}.
If the MIs are linear combinations of scalar integrals $F_\alpha$, we also have to account for any explicit powers of $\epsilon$ in their definitions,
\begin{equation}\label{eq:mi_pole_bound}
    M_i=\sum_\alpha c_{i\alpha}(\epsilon) F_\alpha \, ,\qquad
    \nu(M_i)\geq -2L+\min_\alpha\nu(c_{i\alpha}) \, .
\end{equation}
This estimate can be quite conservative.
We can include the potentially vanishing coefficients in the DEs and determine which of them are zero in the course of the reduction.
If a better bound is already available for some of the MIs, we can of course use it from the outset.

The coefficients selected in this way need not form a closed system.
We differentiate them with respect to all kinematic variables, add any new quasi-MCs appearing on the right-hand sides and repeat until the system closes.
The procedure terminates for any finite set of targets.

With a suitable ordering of the quasi-MCs, the resulting differential system has a block-upper-triangular structure.
\begin{itemize}
    \item \emph{Ordering by sector.}
    Differentiation followed by IBP reduction involves only the original sector and its sub-sectors.
    Placing each sector before its sub-sectors therefore gives a common block-upper-triangular structure for all kinematic variables.
    \item \emph{Ordering by Laurent order.}
    Within a sector we normalize the MIs by powers of $\epsilon$ to align the maximal weights of their coefficients at a given order.\footnote{We use weight here as a guide to the maximal length of the iterated integrals that can occur in a coefficient.}
    Since the diagonal blocks of $A_x(\epsilon)$ are regular at $\epsilon=0$, only $r \geq 0$ in Eq.~\eqref{eq:quasi_expansion} contributes within that sector.
    The derivative of a coefficient of order $n$ then involves coefficients of the same sector only at orders $n$ and below.
    Ordering the coefficients by decreasing $n$ makes this second triangular structure explicit.
\end{itemize}

\subsection{Relations from differential equations and boundary conditions}
\label{sec:boundary_relations}

Linear relations among the quasi-MCs are particularly common at low weights, where only a small number of functions and transcendental constants occur.
The DEs together with suitable boundary conditions determine the physical solution and hence, in principle, also all the relations satisfied by this solution.
We now discuss how to extract such relations without first constructing a canonical basis or integrating the DEs for general kinematics.

Let $\vec{\mathcal{Q}}$ collect the quasi-MCs and write their DEs in a kinematic variable $x$ as
\begin{equation}
    \partial_x \vec{\mathcal{Q}}(x) = \mathcal{A}(x) \vec{\mathcal{Q}}(x) \,,
\end{equation}
where we have suppressed the dependence on the other variables.
The simplest case arises when some rows of the connection matrices vanish for all kinematic variables.
The corresponding quasi-MCs are constants, and any rational linear relation among their boundary values holds for arbitrary kinematics.
For instance, several Laurent coefficients of a product of massive tadpoles can be rational multiples of one another, as we will see in Section~\ref{subsec:42}.
It is often convenient to absorb common factors of Gamma functions into the normalization of all MIs so that the transcendental constants from their expansion drop out.

The same observation applies to linear combinations of quasi-MCs whose derivatives vanish.
We may therefore start with a relation among the boundary values and check whether the derivative of the corresponding combination vanishes in each kinematic variable.
If the derivative does not vanish directly upon substitution of the DEs, it may still vanish as a consequence of other relations among the quasi-MCs.
To see how to find these, suppose that a row vector $\mathcal{R}_1$ of rational functions satisfies $\mathcal{R}_1\vec{\mathcal{Q}}=0$ for general kinematics.
Differentiation gives
\begin{equation}
    \mathcal{R}_2 \vec{\mathcal{Q}} = 0 \, , \quad
    \mathcal{R}_2 = \partial_x \mathcal{R}_1+\mathcal{R}_1 \mathcal{A} \, .
\end{equation}
We repeat this step in all kinematic variables until the rank of the collected relations stops increasing.
In particular, a single vanishing coefficient $\mathcal{Q}_j$ gives a relation among all the coefficients entering its derivative.
We also obtain relations directly from Eq.~\eqref{eq:quasi_expansion}.
If the expansion of $M_i$ starts at or above order $\epsilon^p$, differentiation cannot produce a lower power of $\epsilon$ on the left-hand side.
All terms of order $\epsilon^n$ with $n<p$ on the right-hand side must therefore cancel.

When the coefficients of a relation depend on the kinematic variables, their values at a single point give little information about their functional form.
We can obtain much more information from the same boundary data by using the DEs to generate a local expansion.
Since we can clear the denominators of any rational relation, we seek a polynomial row vector of total degree at most $D$ such that
\begin{equation}\label{eq:local_relation_ansatz}
    \vec{P}(\bm{x})\,\vec{\mathcal{Q}}(\bm{x})=0 \, , \quad
    P_j(\bm{x})=\sum_{|\bm{\alpha}|\leq D} c_{j,\bm{\alpha}} (\bm{x} - \bm{x}_0)^{\bm{\alpha}} \, ,
\end{equation}
where $\bm{x}$ collects the kinematic variables, $\bm{\alpha}$ collects the powers and $\bm{x}_0$ is the expansion point.
We may apply this ansatz to the smaller system left after eliminating all redundancies found so far.

In several variables it is convenient to expand along straight lines $\bm{x}=\bm{x}_0+\lambda\bm{v}$ with different generic directions $\bm{v}$.
Suppose first that the physical solution is analytic at $\bm{x}_0$.
Writing $\mathcal{A}_i$ for the connection in $x_i$, we have
\begin{equation}\label{eq:local_relation_lines}
    \frac{\dif \vec{\mathcal{Q}}}{\dif\lambda}
    = \left( \sum_i v_i \mathcal{A}_i(\bm{x}_0+\lambda\bm{v}) \right) \vec{\mathcal{Q}} \, ,\quad
    \vec{\mathcal{Q}}(\bm{x}_0+\lambda\bm{v})
    = \sum_{n\geq 0} \lambda^n \vec{q}_n(\bm{v}) \, .
\end{equation}
At a regular point, matching powers of $\lambda$ determines the $\vec{q}_n$ recursively from $\vec{q}_0$.
At a singular point of the DEs one must check that the assumed regularity and the available boundary data suffice to fix the expansion.
Substituting the series into Eq.~\eqref{eq:local_relation_ansatz} gives the homogeneous linear equations
\begin{equation}
    \sum_j \sum_{|\bm{\alpha}|\leq\min(D,n)}
    c_{j,\bm{\alpha}}\,\bm{v}^{\bm{\alpha}} \, q_{j,n-|\bm{\alpha}|}(\bm{v})=0 \,,
    \quad (n\geq 0) \, .
\end{equation}
We solve for the same coefficients $c_{j,\bm{\alpha}}$ on all lines, increasing the expansion order and the number of directions as needed.
We increase $D$ successively and retain rows independent over the field of rational functions, since polynomial multiples of a relation also solve the linear equations.

How much do we need to know about the boundary values to carry out this procedure?
Suppose, for example, that at a rational point $\bm{x}_0$ we can write
\begin{equation}\label{eq:boundary_constants}
    \vec{q}_0 = \sum_{a=1}^{m} b_a\,\vec{r}_a \, ,
\end{equation}
where the $\vec{r}_a$ are rational vectors and the $b_a$ are constants.
For DEs with rational entries and rational directions $\bm{v}$, the recursion in Eq.~\eqref{eq:local_relation_lines} then gives rational linear combinations of the same $b_a$ at every Taylor order.
We can match the coefficients of each $b_a$ separately, solve the resulting linear systems over finite fields and reconstruct the rational coefficients.
For instance, if several boundary values are proportional to $\zeta_3$ with rational prefactors, only the ratios of the prefactors matter for this matching.
We do not even need to know that the common factor is $\zeta_3$.

In practice, we can evaluate the MIs numerically to high precision at $\bm{x}_0$ and search for integer relations among their Laurent coefficients.
We can take the remaining boundary values as the $b_a$ in Eq.~\eqref{eq:boundary_constants} and leave them unevaluated.
This is particularly useful when the choice of constants for an analytic reconstruction would require knowledge of the letters of the canonical DEs, which we have yet to determine.
If we miss a relation among the $b_a$, matching them separately may give fewer relations among the quasi-MCs.
Conversely, a spurious numerical relation can lead to an incorrect reduction.
We will illustrate the numerical procedure and the checks we perform in Section~\ref{subsec:43}.

The same search applies when the boundary data are given by an asymptotic expansion at a singular point.
Suppose that the quasi-MCs admit a Laurent expansion in a local variable $\lambda$ with coefficients polynomial in $L_\lambda=\log\lambda+c$, where the constant $c$ can be chosen according to the boundary data.
Writing $\mathcal{A}_\lambda$ for the connection in $\lambda$, we expand
\begin{equation}\label{eq:asymptotic_expansion}
    \lambda\mathcal{A}_\lambda = \sum_m A_m \lambda^m \, ,\quad
    \vec{\mathcal{Q}} = \sum_{n,\ell} \vec{q}_{n,\ell} \lambda^n L_\lambda^\ell \, .
\end{equation}
Matching powers of $\lambda$ and $L_\lambda$ in the DEs gives
\begin{equation}\label{eq:asymptotic_recursion}
    n\vec{q}_{n,\ell} + (\ell+1) \vec{q}_{n,\ell+1}
    = \sum_m A_m \vec{q}_{n-m,\ell} \, .
\end{equation}
If $\mathcal{A}_\lambda$ is strictly upper triangular, the constant terms $\vec{q}_{0,0}$ alone determine the expansion.
Indeed, working from the last row upwards, we know the right-hand side at each step.
For $n\ne 0$ we solve in descending powers of $L_\lambda$, while for $n=0$ the DEs fix every logarithmic term and leave one integration constant per row.
We then substitute the expansion into Eq.~\eqref{eq:local_relation_ansatz} and match each power of $\lambda$ and $L_\lambda$ separately.

A truncated local expansion only gives candidate relations.
We collect them in a matrix $\mathcal{R}$, close the set under differentiation as above and check the resulting identities exactly in all variables,
\begin{equation}\label{eq:relation_closure}
    \partial_i \mathcal{R} + \mathcal{R} \mathcal{A}_i = \mathcal{C}_i \mathcal{R} \, .
\end{equation}
It follows that $\vec{h} = \mathcal{R} \vec{\mathcal{Q}}$ satisfies the homogeneous system $\partial_i \vec{h} = \mathcal{C}_i \vec{h}$.
At a regular point it suffices to verify that all components of $\vec{h}$ vanish there.
At a singular point, suppose that along a generic line $\vec{h}$ is analytic and satisfies $\lambda\,\dif\vec{h}/\dif\lambda=(B_0+\mathcal{O}(\lambda))\vec{h}$.
If $\vec{h}(0)=0$, a first nonzero Taylor coefficient at order $n>0$ would be an eigenvector of $B_0$ with eigenvalue $n$.
Thus the absence of positive integer eigenvalues suffices to prove the relations.
If such eigenvalues occur, the corresponding Taylor orders require separate checks.

\subsection{Differential equations for the master coefficients}
\label{sec:mc_equations}

We collect the independent relations found so far into a matrix $\mathcal{R}(x)$ satisfying $\mathcal{R}(x) \vec{\mathcal{Q}}(x) = 0$.
Row reduction of $\mathcal{R}(x)$ identifies the free components of $\vec{\mathcal{Q}}$, which we call \emph{master coefficients} (MCs).
The same reduction expresses every eliminated coefficient in terms of these MCs.
The choice of MCs is not unique, and we give preference to coefficients of lower maximal weight.
They are independent modulo the relations we have found, and we make no claim that the resulting set is minimal.

If $\mathcal{P}$ selects the free components and $\mathcal{E}$ collects the reduction rules, we have
\begin{equation}
    \vec{\mathcal{C}} = \mathcal{P} \vec{\mathcal{Q}} \, , \quad
    \vec{\mathcal{Q}} = \mathcal{E}(x) \vec{\mathcal{C}} \, , \quad
    \mathcal{P} \mathcal{E}(x) = I \, .
\end{equation}
Each row of $\mathcal{P}$ contains a single unit entry and zeros elsewhere.
Since $\mathcal{P}$ is constant, the MC equations are
\begin{equation}
    \partial_x \vec{\mathcal{C}}(x) = \mathcal{B}(x) \vec{\mathcal{C}}(x) \, , \quad \mathcal{B}(x) = \mathcal{P} \mathcal{A}(x) \mathcal{E}(x)  \, .
\end{equation}

We can check the reduction directly in terms of $\mathcal{E}$.
For each kinematic variable we verify the identity
\begin{equation}\label{eq:embedding_check}
    \partial_x \mathcal{E} + \mathcal{E} \mathcal{B} = \mathcal{A} \mathcal{E} \, .
\end{equation}
This ensures that $\mathcal{E}\vec{\mathcal{C}}$ satisfies the original DEs.
It remains to check that it also satisfies the boundary conditions for $\vec{\mathcal{Q}}$.
For a strictly upper-triangular system at a logarithmic singularity, Eq.~\eqref{eq:asymptotic_recursion} shows that it suffices to compare the constant terms of $\mathcal{E} \vec{\mathcal{C}}$ and $\vec{\mathcal{Q}}$.
If $\mathcal{E}$ has poles at the boundary, we expand the product before extracting these terms.

Eliminating these redundancies at this stage reduces the number of components and couplings that we need to treat in the construction of a canonical basis.

\subsection{Additional information from the singularity structure}
\label{sec:singularity_structure}

In the above discussion we have assumed only a conservative bound on the pole order of each MI.
A more detailed knowledge of the ultraviolet (UV) and infrared (IR) divergences can simplify the calculation considerably.
For example, if an MI is finite, we can drop all its pole terms from the outset and use the DEs at negative orders in $\epsilon$ to obtain relations among other quasi-MCs.
We can make use of such information also for integrals outside the chosen MI basis.
Let $F(\epsilon)$ be an integral or a linear combination of integrals whose Laurent expansion starts at or above order $\epsilon^p$.
After IBP reduction, we can express $F(\epsilon)$ in terms of the MIs $M_i(\epsilon)$ as
\begin{equation}
    F(\epsilon) = \sum_i c_i(\epsilon) \, M_i(\epsilon) \, ,
\end{equation}
where we have suppressed the dependence on the kinematic variables for simplicity.
Individual terms on the right-hand side can start below order $\epsilon^p$.
Writing $c_i^{(r)}$ for the Laurent coefficients of the reduction factors, we obtain
\begin{equation}
    \sum_i \sum_r c_i^{(r)} M_i^{(n-r)} = 0 \, ,\quad n<p \, .
\end{equation}

The usefulness of these relations depends on how well we can bound the order of the poles of $F$.
One way to do so is to analyze the scaling regions in a Feynman parametric representation with the help of Newton polytopes~\cite{Schultka:2018nrs, Arkani-Hamed:2022cqe, Salvatori:2024nva}.
The analysis is particularly simple if we can choose a kinematic region in which all terms of the second Symanzik polynomial $\mathcal{F}$ have the same sign.
For positive Feynman parameters these terms cannot cancel, and $\mathcal{F}$ can vanish only at the boundary of the integration domain.
In this case we can determine the degree of divergence in a given region by scaling the Feynman parameters and counting powers of the scaling parameter.

For some non-planar integrals, however, there may be no such choice of kinematics.
Consider, for example, massless $2\to 2$ scattering.
For a non-planar graph all three channels can contribute to $\mathcal{F}$, giving rise to terms proportional to $-s$, $-t$ and $-u$~\cite{Gardi:2024dissecting}.
Since $s+t+u=0$, we cannot choose the three invariants to have the same sign.
Terms of opposite signs in $\mathcal{F}$ can then cancel even if all Feynman parameters are of order one.
Similarly, when a subset of the parameters becomes small, the leading terms in $\mathcal{F}$ can cancel for particular ratios of the parameters.
When $\mathcal{F}$ appears in the denominator, such a cancellation enhances the integrand in a region which is difficult to identify by power counting.
Indeed, the Newton polytope records the powers of the Feynman parameters in each monomial and is insensitive to the relative signs of their coefficients.
In asymptotic expansions such cancellations can give rise to the so-called hidden regions in Minkowski kinematics~\cite{Gardi:2024dissecting,Gardi:2026mcx}.

A zero of $\mathcal{F}$ in the interior does not by itself imply a pole in $\epsilon$.
In many cases we can deform the integration contour away from the zero in accordance with the Feynman prescription.
If the contour is pinched, we have to examine the behavior of the integrand in the vicinity of the pinch to decide whether it gives rise to a divergence.
Examples of such pinches occur already at three loops in the above scattering process~\cite{Gardi:2024dissecting}.
In such cases, convergence in all the regions found by endpoint power counting alone is insufficient to establish finiteness.
An advantage of the method of Section~\ref{sec:boundary_relations} is that we need not settle this question for each MI before setting up the reduction.

Further relations follow when UV or IR divergences cancel in linear combinations of integrals.
Such cancellations can produce finite integrals even when the individual terms are divergent~\cite{Gambuti:2023eqh, delaCruz:2024xsm, Dhani:2026cxx}.
Reference~\cite{Ma:2025mog} exploits this observation systematically to reduce $\epsilon$-expanded integrals, using \texttt{Asy2}~\cite{Pak:2010pt,Jantzen:2012mw} to analyze the IR regions.
For our comparison with the reduction based on the DEs and boundary conditions, to identify potentially IR-divergent regions, we introduce a common auxiliary mass in the propagators and use \texttt{SubTropica}~\cite{Giroux:2026tgd} to determine the scaling regions in the small-mass limit~\cite{Ma:2025mog}. We then impose IR convergence by power counting in these regions.
There are two complementary ways to search for IR-finite seed integrals.
We either raise the space-time dimension to improve IR convergence~\cite{vonManteuffel:2014qoa, Ma:2025mog} or search for suitable numerators in the original dimension~\cite{Gambuti:2023eqh, delaCruz:2024xsm}.
In practice, the two searches can yield different independent relations after IBP reduction, so we use seeds from both if necessary.

An IR-finite seed can still have UV divergences.
One option is to subtract them using auxiliary UV families~\cite{Ma:2025mog}.
The finiteness conditions then relate quasi-MCs of the original family to those of the auxiliary families.
We eliminate the latter so that the MCs all belong to the original family.

Alternatively, we can avoid introducing auxiliary families by searching for linear combinations of IR-finite seeds that are also UV convergent.
As in the search for IR-finite numerators, we impose cancellation conditions on the integrands before integration.
Consider IR-finite seeds with integrands $\mathcal{I}_i$ written in a common set of loop variables and with the same integration measure.
In a UV region $R$, we scale the relevant loop momenta with a parameter $\lambda\to\infty$ and expand
\begin{equation}
    \mathcal{I}_i^{(R)}(\lambda)=\sum_n \lambda^n \mathcal{I}_{i,n}^{(R)} \, .
\end{equation}
The scaling of the measure fixes the critical power $n_c^{(R)}$ corresponding to a logarithmic divergence at $\epsilon=0$.
For the combination $\sum_i b_i \mathcal{I}_i$ we require
\begin{equation}
    \sum_i b_i \mathcal{I}_{i,n}^{(R)} = 0 \,,
    \quad \forall n \geq n_c^{(R)} \, .
\end{equation}
The coefficients $b_i$ are independent of the loop momenta.
Requiring these identities to hold for arbitrary loop momenta gives a linear system for the $b_i$.
For $b_i$ regular at $\epsilon=0$, each solution cancels the potentially divergent terms in all UV regions considered while preserving IR finiteness.
After IBP reduction, the absence of poles in the finite combinations gives relations within the original family.

We can include these relations at any stage of the reduction and differentiate them in the same way as the relations of Section~\ref{sec:boundary_relations}.
How much we gain depends on the family and on the relations already at our disposal.
This can be particularly useful when the boundary values are known only for a subset of the MIs or only up to a certain order in $\epsilon$.

\section{Simplification of the master-coefficient differential equations}
\label{sec:simplification}

Our goal is to find a basis $\vec{g}$ for the MCs in which the DEs take the form
\begin{equation}\label{eq:mc_target}
    \dif\vec{g} = \left( \sum_\alpha C_\alpha \,\dif\log W_\alpha\right) \vec{g} \, ,
\end{equation}
where the $C_\alpha$ are constant strictly upper-triangular matrices and the letters $W_\alpha$ are algebraic functions of the kinematic variables.
The last component of $\vec{g}$ is then constant, and successive integration from the bottom row upwards expresses the other components in terms of iterated integrals~\cite{Chen:1977oja}.
Equation~\eqref{eq:mc_target} extends the coefficient-level treatment of leading divergences in Ref.~\cite{Henn:2022vqp} to several Laurent orders.

The freedom to combine different Laurent orders is one reason why finding a canonical MC basis can be simpler than finding a canonical MI basis.
To see this, consider a change of MI basis from $\vec{M}$ to a canonical one $\vec{J} = T(\epsilon)\vec{M}$, with the kinematic dependence understood.
The entries of the matrix $T(\epsilon)$ are rational functions of $\epsilon$. After expanding in $\epsilon$, we have
\begin{equation}
    \vec{J}^{(n)} = \sum_r T^{(r)} \vec{M}^{(n-r)} \, .
\end{equation}
For a fixed $r$, the same matrix $T^{(r)}$ multiplies $\vec{M}^{(n-r)}$ at every order $n$.
This imposes additional, unnecessary constraints on the choice of linear transformation.
At the coefficient level we can choose the linear combinations separately for each component of $\vec{g}$, and we need not extend this choice to Laurent orders outside the closed system.

\subsection{Integrand-level input for the choice of master coefficients}
\label{subsec:integrand}

For a canonical MI basis satisfying $\dif\vec{M} = \epsilon\,\Omega\,\vec{M}$ with $\Omega$ in $\dif\log$ form, the coefficient equations read $\dif\vec{M}^{(n)}=\Omega\,\vec{M}^{(n-1)}$.
Ordering the coefficients by decreasing $n$ thus gives the strictly upper-triangular structure of Eq.~\eqref{eq:mc_target} already at the level of the quasi-MCs.
Even when a full canonical MI basis is difficult to construct, we can exploit this observation sector by sector.

The integrand-level construction of Refs.~\cite{Chen:2020uyk, Chen:2022lzr} uses $\dif\log$ integrands in Baikov representations~\cite{Baikov:1996rk, Frellesvig:2017aai} and intersection theory~\cite{Mastrolia:2018uzb, Frellesvig:2019kgj} to identify canonical MIs.
This approach allows us to improve the initial MI basis before deriving the full differential system.
Constructing $\dif\log$ integrands without cuts can be cumbersome for multi-loop integrals with several scales.
A maximal cut leaves fewer integration variables and isolates the homogeneous DEs of the sector~\cite{Primo:2016ebd}.
Related integrand constructions have also been developed for elliptic families~\cite{Broedel:2018qkq, Frellesvig:2021hkr, Gorges:2023zgv, Chen:2025hzq, Chaubey:2025adn, Duhr:2025xyy, Yang:2025ofz}.
Here we restrict our attention to MPL families.

To see precisely what the maximal cut determines, consider a sector $a$ in which we have found a canonical basis on the cut.
Denote its MIs by $\vec{M}_a$ and write $b<a$ for a proper subsector.
Before taking the cut, the equations have the form
\begin{equation}\label{eq:mc_sector_cut}
    \dif\vec{M}_a=\epsilon\,\Omega_{aa}\vec{M}_a
    +\sum_{b<a}B_{ab}(\epsilon)\vec{M}_b \, ,
\end{equation}
where $\Omega_{aa}$ is in $\dif\log$ form.
All terms in the sum vanish on the maximal cut of sector $a$.
In particular, the cut is insensitive to the replacement
\begin{equation}
    \vec{M}_a\longrightarrow\vec{M}_a+\sum_{b<a}T_{ab}(\epsilon)\vec{M}_b \, .
\end{equation}
Determining the lower-sector contributions needed to bring the full MI equations into $\epsilon$-form can still require substantial work.

For the MC equations we can work directly with the original $B_{ab}$ without solving for the $T_{ab}$.
Expanding Eq.~\eqref{eq:mc_sector_cut} gives
\begin{equation}
    \dif\vec{M}_a^{(n)}=\Omega_{aa}\vec{M}_a^{(n-1)}
    +\sum_{b<a}\sum_r B_{ab}^{(r)}\vec{M}_b^{(n-r)} \, .
\end{equation}
The only same-sector term involves the preceding Laurent order.
If $B_{ab}$ has poles in $\epsilon$, the resulting higher-order coefficients still belong to a sector that appears later in our ordering.
Thus, if a canonical basis is available on every maximal cut, the quasi-MC system is already strictly upper triangular.
The lower-sector couplings may still have higher-order poles in the kinematic variables, which we treat by recursive integration in Section~\ref{subsec:off_diagonal}.

When several irreducible scalar products (ISPs) remain on a maximal cut, we may find only a subset of the canonical integrands.
Even this partial information can reduce the number and size of the coupled diagonal blocks.
To decide whether further block reduction is needed, we inspect the same-sector matrices at $\epsilon=0$ in a common ordering for all kinematic variables.
When coupled blocks remain, we use the methods described next.

\subsection{Residual diagonal blocks and differential Galois theory}
\label{subsec:blocks}

We treat the diagonal blocks from the bottom of the system upwards.
For a $1 \times 1$ block with entry $\mathcal{B}(x)$, multiplying the corresponding coefficient by $\mathcal{F}(x)$ removes the diagonal entry if
\begin{equation}
    \partial_x \mathcal{F}(x) + \mathcal{F}(x) \mathcal{B}(x) = 0 \, ,
\end{equation}
with the solution
\begin{equation}
    \mathcal{F}(x) = \exp\left(-\int \mathcal{B}(x) \, \dif x \right) .
\end{equation}
For several variables $\bm x=(x_1,\ldots,x_m)$, the same factor must satisfy
\begin{equation}
    \partial_{i} \mathcal{F}(\bm{x}) + \mathcal{F}(\bm{x}) \mathcal{B}_i(\bm{x}) = 0 \,,
\end{equation}
and flatness implies the integrability condition
\begin{equation}
    \partial_{i} \mathcal{B}_j(\bm{x}) - \partial_{j} \mathcal{B}_i(\bm{x}) = 0 \, .
\end{equation}
On a simply connected domain free of singularities, we can therefore obtain $\mathcal{F}$ by integrating $-\sum_i\mathcal{B}_i\,\dif x_i$ and exponentiating the result.
For the MPL systems considered here, this rescaling factor is algebraic.
For a block of size $N\geq 2$, we first reduce it to $1 \times 1$ blocks using solutions of the dual system or a rational ansatz for an associated Riccati equation.

\subsubsection{Dual systems, Riccati equations and rational solutions}
\label{subsubsec:31}
Let $\mathcal{A}$ be a rational $N\times N$ diagonal block of the coefficient system.
Since a change of basis within this block preserves the block-upper-triangular structure, we suppress contributions from lower blocks and consider the homogeneous system
\begin{equation}\label{eq:block_u}
    \partial_x\vec{u}=\mathcal{A}\vec{u} \,,
\end{equation}
and its dual
\begin{equation}\label{eq:block_v}
    \partial_x\vec{v}=-\mathcal{A}^{\mathrm{T}}\vec{v} \, .
\end{equation}
For any pair of solutions, $\partial_x(\vec{v}^{\mathrm{T}}\vec{u})=0$.
Thus a single nonzero algebraic solution $\vec{v}$ of the dual system gives a linear combination of the components of $\vec{u}$ that is constant in $x$.

We first show why the dual system admits an algebraic solution for MPL-type systems.
We then show how to split the block using a rational Riccati ansatz even when the algebraic solutions are not known explicitly.

\paragraph*{Differential Galois theory.}
We need to distinguish algebraic solutions from those involving transcendental functions, and to identify combinations of solutions that are rational in $x$.
Differential Galois theory allows us to do both by studying the symmetries of the solutions~\cite{van_der_Put:2003}.

Let $U$ be a fundamental solution matrix of~\eqref{eq:block_u}, whose columns form a basis of the complex solution space $\mathcal{S}$.
The Picard--Vessiot field of~\eqref{eq:block_u} is the smallest field of functions containing $K=\mathbb C(x)$ and all entries of $U$ that is closed under $\partial_x$ and has no new constants.
In our case, $\partial_x U=\mathcal{A} U$ with $\mathcal{A}$ rational, so all derivatives of $U$ can already be expressed in terms of its entries and rational functions.
This field also contains the entries of $V\equiv (U^{-1})^{\mathrm{T}}$, a fundamental matrix of the dual system~\eqref{eq:block_v}.

For the MPL-type systems considered here, we assume that the entries of $U$ can be expressed as linear combinations of iterated integrals of algebraic $\dif\log$ forms with algebraic prefactors.
We choose a Picard--Vessiot extension $E$ of $K$ containing all algebraic prefactors, letters and individual iterated integrals appearing in the entries of $U$.
Since $E$ is closed under differentiation, it also contains all lower-length iterated integrals arising from successive differentiation of those appearing in $U$.

The differential Galois group $G=\operatorname{Gal}(E/K)$ consists of all field automorphisms $\sigma$ of $E$ that leave every rational function unchanged and commute with differentiation.
Applying $\sigma$ to the differential equation gives
\begin{equation}
    \partial_x\sigma(U)=\sigma(\mathcal{A} U)=\mathcal{A}\,\sigma(U) \, .
\end{equation}
Thus $\sigma(U)$ is another fundamental matrix of the same system.
Since $\partial_x(U^{-1}\sigma(U))=0$, the action of $\sigma$ simply mixes the columns of $U$ with constant coefficients,
\begin{equation}
    \sigma(U)=U M_\sigma \, , \qquad M_\sigma\in\mathrm{GL}_N(\mathbb C) \, .
\end{equation}

Let $E_0$ be the subfield of all functions in $E$ algebraic over $K$, and let $H=\operatorname{Gal}(E/E_0)$ consist of those elements of $G$ that also fix every function in $E_0$.
For example, if $E=K(\sqrt{x},\log x)$, an element of $G$ can change the sign of $\sqrt{x}$ and shift $\log x$ by a constant.
In $H$ only the shift is allowed.
In general, $G$ maps algebraic functions to algebraic functions since it leaves the coefficients of their defining polynomials unchanged.
Thus $G$ preserves $E_0$ as a field, and $H$ is a normal subgroup of $G$.

The crucial point is that invariance also works in the reverse direction.
For any $f\in E$, the fixed-field theorem of Picard--Vessiot theory~\cite{van_der_Put:2003} gives
\begin{equation}
    \begin{aligned}
        h(f)=f\quad\text{for all }h\in H
        &\quad\Longleftrightarrow\quad f\in E_0
        \quad\text{(algebraic)} \, ,\\
        \sigma(f)=f\quad\text{for all }\sigma\in G
        &\quad\Longleftrightarrow\quad f\in K
        \phantom{{}_0}\quad\text{(rational)} \, .
    \end{aligned}
\end{equation}
We denote these two fixed fields by $E^H$ and $E^G$, respectively.

\paragraph*{Algebraic solutions.}
Let $\mathcal{S}_\omega$ consist of solutions whose entries are $E_0$-linear combinations of iterated integrals of length at most $\omega$, and set $\mathcal{S}_{-1}=0$.
Constants have length zero, so $\mathcal{S}_0$ consists precisely of the algebraic solutions.

For $h\in H$, the operator $h-1$ lowers the length by at least one.
Indeed, it annihilates $E_0$, and for an iterated integral satisfying $\partial_x I_\omega=I_{\omega-1}\,\partial_x\log W$ with $W\in E_0$, we have
\begin{equation}
    \partial_x (h-1)I_\omega
    =((h-1)I_{\omega-1})\,\partial_x\log W \, .
\end{equation}
Induction on $\omega$ and integration up to a constant give
\begin{equation}\label{eq:H_fixed}
    (h-1)\mathcal{S}_\omega\subseteq\mathcal{S}_{\omega-1} \, .
\end{equation}
Since the entries of $U$ have bounded length, $\mathcal{S}_\omega=\mathcal{S}$ for sufficiently large $\omega$.
By Eq.~\eqref{eq:H_fixed}, the first nonzero space in this filtration is fixed pointwise by $H$.
Since $E^H=E_0$, it follows that $\mathcal{S}_0=\mathcal{S}^H\neq 0$.

In a basis adapted to the filtration, Eq.~\eqref{eq:H_fixed} makes every matrix representing $H$ upper triangular with unit diagonal.
For this choice of $U$, the corresponding dual matrix $V$ transforms as $h(V)=V(M_h^{-1})^{\mathrm{T}}$ for $h\in H$.
Since $(M_h^{-1})^{\mathrm{T}}$ is lower triangular with unit diagonal, the last column of $V$ is fixed by $H$ and is therefore algebraic.

\paragraph*{Direct solution of the dual system.}
Once we have found a nonzero algebraic solution $\vec{v}$ of Eq.~\eqref{eq:block_v}, we can use $\vec{v}^{\mathrm{T}}\vec{u}$ as the last component of the new basis.
Permuting the components if necessary so that $v_N\neq 0$, we leave the first $N-1$ components unchanged and set
\begin{equation}\label{eq:dual_block_transform}
    \tilde{\vec{u}}=X\vec{u} \, , \qquad
    X=\begin{bmatrix}
        I_{N-1} & 0 \\
        v_1\ \cdots\ v_{N-1} & v_N
    \end{bmatrix} \, .
\end{equation}
The last row of $\partial_x X+X\mathcal{A}$ vanishes because $\partial_x\vec{v}^{\mathrm{T}}+\vec{v}^{\mathrm{T}}\mathcal{A}=0$.
The transformed connection therefore takes the form
\begin{equation}
    \mathcal{B}=(\partial_x X+X\mathcal{A})X^{-1}
    =\begin{bmatrix}
        \mathcal{B}_{11} & \mathcal{B}_{12} \\
        0 & 0
    \end{bmatrix} \, ,
\end{equation}
leaving only the $(N-1)\times(N-1)$ diagonal block $\mathcal{B}_{11}$ to be reduced recursively.

Solving the dual system explicitly can be difficult for larger blocks or for several kinematic variables.
To isolate a scalar block, however, we can divide the last row of $X$ by $v_N$.
This preserves the zero lower-left block but changes the last diagonal entry to $-\partial_x\log v_N$.
We can therefore seek the ratios $v_i/v_N$ directly and deal with the scalar rescaling afterwards.

\paragraph*{Rational Riccati solutions.}
We now show how to generalize this construction to a split into two blocks and determine when the required ratios are rational.
Although an individual algebraic solution may change under $\sigma\in G$, its image is still an algebraic solution of the same system.
Hence $G$ preserves the entire subspace $\mathcal{S}_0$.
Let $D=\dim_{\mathbb C}\mathcal{S}_0$.
For $D<N$, arrange a basis of $\mathcal{S}_0$ into the columns of $U_0$ and permute the components so that the top $D\times D$ minor is nonzero.
Define
\begin{equation}\label{eq:subspace_R}
    U_0=\begin{bmatrix} U_t \\ U_b \end{bmatrix} \, , \qquad
    R^{\mathrm{T}}=-U_b U_t^{-1} \, .
\end{equation}
For each $\sigma\in G$, invariance gives $\sigma(U_0)=U_0 C_\sigma$ with $C_\sigma\in\mathrm{GL}_D(\mathbb C)$.
Hence
\begin{equation}
    \sigma(R^{\mathrm{T}})=-(U_b C_\sigma)(U_t C_\sigma)^{-1}
    =R^{\mathrm{T}} \, .
\end{equation}
Thus $R^{\mathrm{T}}$ has rational entries, even when the individual columns of $U_0$ involve algebraic roots.

The rational transformation
\begin{equation}
    X=\begin{bmatrix} I_D & 0 \\ R^{\mathrm{T}} & I_{N-D} \end{bmatrix}
    \qquad\text{gives}\qquad
    XU_0=\begin{bmatrix} U_t \\ 0 \end{bmatrix} \, .
\end{equation}
Since $\partial_x(XU_0)=\mathcal{B} XU_0$ and $U_t$ is invertible, the lower-left block of $\mathcal{B}$ vanishes.
Writing this condition in terms of the corresponding blocks of $\mathcal{A}$ gives the matrix Riccati equation
\begin{equation}\label{eq:Riccati_R}
    \partial_x R^{\mathrm{T}}+R^{\mathrm{T}}\mathcal{A}_{11}
    -\mathcal{A}_{22}R^{\mathrm{T}}
    -R^{\mathrm{T}}\mathcal{A}_{12}R^{\mathrm{T}}
    +\mathcal{A}_{21}=0 \, .
\end{equation}
In practice we can thus search directly for a rational solution of Eq.~\eqref{eq:Riccati_R} without computing $U_0$.

\paragraph*{Vector Riccati equations.}
For $D=1$ or $D=N-1$, $R^{\mathrm{T}}$ is a column or row vector, respectively.
In the row-vector case we may multiply the last row of $X$ by a common denominator of the entries of $R^{\mathrm{T}}$ without spoiling the block-upper-triangular form, as in Section~\ref{subsubsec:33}.
These two cases exhaust all proper splits for $N\leq 3$.
If $D=N$, the entire block is algebraic and can be removed using $X=U_0^{-1}$ for a fundamental matrix $U_0$.
In this case a rational vector Riccati solution need not exist, but small algebraic blocks can often be solved directly with computer algebra systems.

In many applications, $E_0$ is generated over $K$ by unnested square roots of rational functions.
In this case $G/H$ is a finite Abelian group, so its action on $\mathcal{S}_0$ splits into one-dimensional representations.
Thus some nonzero algebraic solution transforms by an overall constant factor under each element of $G$, making its component ratios rational.
This guarantees a rational vector Riccati solution for any block size $N\geq 2$.

For simplicity, we have presented the above discussion for a single kinematic variable $x$.
When several kinematic variables $x_1,\ldots,x_m$ are involved, we need a single transformation that splits a given diagonal block in the DEs for all variables simultaneously.
Finding a rational solution of the Riccati equation for each variable separately would not suffice, since the solutions need not coincide.

The full system of DEs satisfies the integrability conditions.
Since the connection matrices have a common block-upper-triangular structure, the diagonal blocks of their commutators are simply the commutators of the corresponding diagonal blocks.
The integrability conditions thus hold for each diagonal block separately.
For a given block we can therefore consider the common solution space of the equations
\begin{equation*}
    \partial_{x_i}\vec{u}=\mathcal{A}_{x_i}\vec{u} \, ,\qquad i=1,\ldots,m \, .
\end{equation*}
Under the same MPL assumptions, the differential Galois theory argument above applies to this space with $K=\mathbb C(x_1,\ldots,x_m)$~\cite{van_der_Put:2003,Cassidy:Singer:2006}.

In particular, the columns of $U_0$ in Eq.~\eqref{eq:subspace_R} are now algebraic solutions of all $m$ equations.
Differentiating $R^{\mathrm{T}}=-U_b U_t^{-1}$ with respect to each $x_i$ and using $\partial_{x_i}U_0=\mathcal{A}_{x_i}U_0$, we find that the same rational matrix $R$ satisfies Eq.~\eqref{eq:Riccati_R} in all variables.
In practice we can thus make a single rational ansatz for $R$ and determine its coefficients by imposing all $m$ Riccati equations simultaneously, as we illustrate in Section~\ref{subsubsec:33}.

\subsubsection{Examples using direct solutions of the dual systems}
\label{subsubsec:32}
For a $2\times 2$ block, the transformation~\eqref{eq:dual_block_transform} leaves only one scalar diagonal entry to be removed by rescaling.
Consider first a single variable $x$ and the connection matrix
\begin{equation}
    \mathcal{A} =
    \begin{bmatrix}
        \frac{1}{x(x+1)} & \frac{2}{x(x+1)} \\
        -\frac{1+x}{x} & -\frac{2}{x}
    \end{bmatrix} \, .
\end{equation}
The dual system admits the polynomial solution
\begin{equation}
    \vec{v} =
    \begin{bmatrix}
        x(1+x)\\
        2x
    \end{bmatrix} \, .
\end{equation}
Taking $\vec{v}^{\mathrm{T}}$ as the last row of $X$ and keeping the first component unchanged, we obtain
\begin{equation}
    X =
    \begin{bmatrix}
        1 & 0 \\
        x(1+x) & 2x
    \end{bmatrix} \, , \quad
    \mathcal{B} = X \cdot \mathcal{A} \cdot X^{-1} + \partial_x X \cdot X^{-1} =
    \begin{bmatrix}
        -\frac{1}{1+x} & \frac{1}{x^2(1+x)} \\
        0 & 0
    \end{bmatrix} \, .
\end{equation}
The vanishing last row of $\mathcal{B}$ means that the second transformed component is constant in the homogeneous system.
Multiplying the first component by $1+x$ then removes the remaining diagonal entry.

For two independent variables $s$ and $t$, we need a common solution of the two dual equations.
Consider the connection matrices
\begin{equation}
    \mathcal{A}_s=
    \begin{bmatrix}
        \frac{-s(-2+t)+t(2+t)}{(s+t)(s(-2+t)-2t)} & \frac{-t}{s(s(-2+t)-2t)} \\
        \frac{t^2}{(s+t)^2} & -\frac{1}{s+t}
    \end{bmatrix} \, , \quad
    \mathcal{A}_t=
    \begin{bmatrix}
        \frac{s(2+s-t)+2t}{(s+t)(s(-2+t)-2t)} & \frac{-s}{t(s(-2+t)-2t)} \\
        \frac{s^2}{(s+t)^2} & -\frac{1}{s+t}
    \end{bmatrix} \, .
\end{equation}
Solving $\partial_i\vec{v}=-\mathcal{A}_i^{\mathrm{T}}\vec{v}$ simultaneously for $i=s,t$ and taking $\vec{v}^{\mathrm{T}}$ as the second row of $X$, we obtain
\begin{equation}
    X=
    \begin{bmatrix}
        1 & 0 \\
        \frac{st(s+t)}{s(-2+t)-2t} & -\frac{(s+t)^2}{s(-2+t)-2t}
    \end{bmatrix} \, ,
\end{equation}
which yields the transformed connections
\begin{equation}
    \mathcal{B}_s=
    \begin{bmatrix}
        -\frac{1}{s+t} & \frac{t}{s(s+t)^2} \\
        0 & 0
    \end{bmatrix} \, , \quad 
    \mathcal{B}_t=
    \begin{bmatrix}
        -\frac{1}{s+t} & \frac{s}{t(s+t)^2} \\
        0 & 0
    \end{bmatrix} \, .
\end{equation}
Both matrices have a vanishing last row, and a single rescaling of the first component by $s+t$ removes the remaining diagonal entries in both variables.

\subsubsection{An example using the Riccati ansatz}
\label{subsubsec:33}
In the preceding examples we determined the entire last row of $X$ by solving the dual system.
To isolate a scalar block, however, it suffices to determine the ratios of the entries in that row.
Its overall normalization can be fixed later by a scalar rescaling.

Consider a $3\times 3$ block depending on two kinematic variables $s$ and $t$.
Its homogeneous equations are
\begin{equation}\label{eq:db_cut_block_de}
    \partial_x\vec{u}=\mathcal{A}_x\vec{u} \, , \qquad x\in\{s,t\} \, ,
\end{equation}
with connection matrices
\begin{equation}\label{eq:db_As}
\resizebox{\dimexpr\linewidth-4em\relax}{!}{%
  \setlength{\arraycolsep}{2pt}
  $\mathcal{A}_s = \begin{bmatrix}
-\dfrac{s^2(t-1)^3 + 2t^3(1+t) + st(t-1)(t^2-t+2)}
{s(t-1)(s+t)(s(t-1)^2 - 4t^2)} &
\dfrac{t^2(3s(t-1) + 2t(2t-1))}
{s(s+t)(s(t-1)^2 - 4t^2)} &
\dfrac{t^2(-3s(t-1) + 2t(1-2t))}
{s(t-1)(s+t)(s(t-1)^2 - 4t^2)} \\
-\dfrac{t(4t + s(5+t))}
{s(s(t-4)-4t)(t-1)(s+t)} &
\dfrac{-s^2(t-4) + 10st + 6t^2}
{s(s(t-4)-4t)(s+t)} &
-\dfrac{t(2t + s(2+t))}
{s(s(t-4)-4t)(t-1)(s+t)} \\
-\dfrac{t(1+t)}{s(t-1)(s+t)} &
\dfrac{t^2}{s(s+t)} &
\dfrac{s+t-st-2t^2}{s(t-1)(s+t)}
  \end{bmatrix} \, ,$
}
\end{equation}
\begin{equation}\label{eq:db_At}
\resizebox{\dimexpr\linewidth-4em\relax}{!}{%
  \setlength{\arraycolsep}{2pt}
  $\mathcal{A}_t = \begin{bmatrix}
\frac{s}{(1+s)(t-1)} + \frac{1}{t}
+ \frac{1}{s+s^2+t+st}
+ \frac{3(s+4t-st)}{s(t-1)^2 - 4t^2} &
\frac{s^2(t-1)^2 + s(t-3)(t-2)t - 4(t-1)t^2}
{(s+t)(s(t-1)^2 - 4t^2)} &
-\frac{s^2(t-1)^2 + s(t-3)(t-2)t - 4(t-1)t^2}
{(t-1)(s+t)(s(t-1)^2 - 4t^2)} \\
\frac{-3s^2(t-1) - 2st(t-6) + 8t^2}
{(s(t-4)-4t)(t-1)t(s+t)} &
\frac{1}{2} \left(
\frac{3(s-4)}{s(t-4)-4t}
+ \frac{1}{t} - \frac{2}{s+t} \right) &
\frac{-2s^2(t-1) - st(t-6) + 4t^2}
{(s(t-4)-4t)(t-1)t(s+t)} \\
\frac{s+2t-st}{(t-1)t(s+t)} &
\frac{s}{s+t} &
\frac{t}{(t-1)(s+t)}
  \end{bmatrix} \, .$
}
\end{equation}

To separate the third component from the first two, we seek a row vector $R^{\mathrm{T}}=(y_1,y_2)$ satisfying Eq.~\eqref{eq:Riccati_R} for both $s$ and $t$.
For $N=3$ and $D=2$, the argument in Section~\ref{subsubsec:31} guarantees a rational solution of this form.

A rational ansatz for the Riccati equations was used in Ref.~\cite{Guo:2025dlm} for coefficient systems obtained from a joint expansion in a small mass and $\epsilon$.
Here we work at fixed Laurent orders in $\epsilon$ and retain the full dependence on $s$ and $t$.
We introduce a common denominator and write
\begin{equation}
    y_i=\frac{P_i(s,t)}{Q(s,t)} \, , \qquad i=1,2 \, ,
\end{equation}
where $P_1$, $P_2$ and $Q$ are polynomials.
We choose the degrees of the numerators by comparing the denominators in different rows of the connection matrices.

After substituting the ansatz into both Riccati equations, we clear denominators and equate the coefficient of each monomial in $s$ and $t$ to zero.
This gives homogeneous quadratic equations $q_a(\vec{c})=0$ for the polynomial coefficients $\vec{c}$.
We fix the common normalization by setting one nonzero coefficient of $Q$ to unity.
We then use Newton's method to minimize $\sum_a q_a(\vec{c})^2$, sampling the initial values of the remaining coefficients from $[-2,2]$.
Repeated runs indicate which monomials to retain in each polynomial.
Solving the resulting reduced system symbolically gives
\begin{equation}
    P_1=s(t-1)^2-4t^2 \, , \qquad
    P_2=(1-t)Q \, , \qquad
    Q=s(t-2)(t-1)+2t(1-2t) \, .
\end{equation}
Multiplying the row $(y_1,y_2,1)$ by $Q$ clears the common denominator and gives the transformation
\begin{equation}\label{eq:db_X}
    X=\begin{bmatrix}
        1 & 0 & 0 \\
        0 & 1 & 0 \\
        P_1 & P_2 & Q
    \end{bmatrix} \, .
\end{equation}
For $\vec{\tilde u}=X\vec{u}$, the transformed connections $\mathcal{B}_i=(\partial_i X+X\mathcal{A}_i)X^{-1}$, $i=s,t$, are
\begin{equation}\label{eq:db_Bs}
\resizebox{\dimexpr\linewidth-4em\relax}{!}{%
  \setlength{\arraycolsep}{2pt}
    $\mathcal{B}_s = \begin{bmatrix}
        \frac{-s^2 (-2 + t) (-1 + t)^3 + 4 (1 - 2 t) t^3 + 2 s t (-2 + 6 t - 7 t^2 + 3 t^3)}{s (s (-1 + t)^2 - 4 t^2) (2 (1 - 2 t) t + s (2 - 3 t + t^2))} & 0 & -\frac{t^2 (3 s (-1 + t) + 2 t (-1 + 2 t))}{s (-1 + t) (s + t) (s (-1 + t)^2 - 4 t^2) (2 (1 - 2 t) t + s (2 - 3 t + t^2))} \\
        -\frac{2 t}{s (2 (1 - 2 t) t + s (2 - 3 t + t^2))} & -\frac{1}{s} & -\frac{t (2 t + s (2 + t))}{s (s (-4 + t) - 4 t) (-1 + t) (s + t) (2 (1 - 2 t) t + s (2 - 3 t + t^2))} \\
        0 & 0 & \frac{6 t}{s (s (-4 + t) - 4 t)}
    \end{bmatrix} \, ,$
}
\end{equation}

\begin{equation}\label{eq:db_Bt}
\resizebox{\dimexpr\linewidth-4em\relax}{!}{%
  \setlength{\arraycolsep}{2pt}
    $\mathcal{B}_t = \begin{bmatrix}
        \frac{2 (s^2 (-1 + t)^2 + 4 t^3 + s t (2 + t - t^2))}{t (s (-1 + t)^2 - 4 t^2) (2 (1 - 2 t) t + s (2 - 3 t + t^2))} & 0 & -\frac{s^2 (-1 + t)^2 + s (-3 + t) (-2 + t) t - 4 (-1 + t) t^2}{(-1 + t) (s + t) (s (-1 + t)^2 - 4 t^2) (2 (1 - 2 t) t + s (2 - 3 t + t^2))} \\
        \frac{s + 4 t - s t}{t (2 (1 - 2 t) t + s (2 - 3 t + t^2))} & 0 & \frac{-2 s^2 (-1 + t) - s (-6 + t) t + 4 t^2}{(s (-4 + t) - 4 t) (-1 + t) t (s + t) (2 (1 - 2 t) t + s (2 - 3 t + t^2))} \\
        0 & 0 & \frac{4 (2 - 3 t) t + s (2 - 8 t + 3 t^2)}{(s (-4 + t) - 4 t) (-1 + t) t}
    \end{bmatrix} \, .$
}
\end{equation}
In both matrices the first two entries of the last row vanish, so the derivatives of $\tilde u_3$ depend only on $\tilde u_3$ within this block.
The $(1,2)$ entry also vanishes in both cases.
Thus the ordering $(\tilde u_2,\tilde u_1,\tilde u_3)^{\mathrm{T}}$ makes both connections upper triangular, and the diagonal entries can be removed by scalar rescalings.

\subsection{Dealing with off-diagonal entries}
\label{subsec:off_diagonal}

After reducing the diagonal blocks and rescaling the individual coefficients, we are left with a strictly upper-triangular system
\begin{equation}
    \dif f_i=\sum_{j>i}\omega_{ij} f_j \, ,
\end{equation}
where the $\omega_{ij}$ are one-forms in the kinematic variables.
The triangular structure allows us to treat the remaining couplings, including those to lower sectors, by integrating one matrix element at a time.

\paragraph*{Recursive elimination.}
Suppose that all rows below row $i$ are already in $\dif\log$ form.
We work along row $i$ from left to right, starting with $j=i+1$.
At each step we seek a decomposition of the current entry
\begin{equation}\label{eq:mc_exact_log}
    \omega_{ij}=\dif h_{ij}+\sum_\alpha c_{ij}^{(\alpha)}\,\dif\log W_\alpha \, ,
\end{equation}
where $h_{ij}$ and the letters $W_\alpha$ are algebraic functions of the kinematic variables and the $c_{ij}^{(\alpha)}$ are constants.
The redefinition $\tilde f_i=f_i-h_{ij}f_j$ gives
\begin{equation}
    \dif\tilde f_i=\dif f_i-(\dif h_{ij})f_j
    -h_{ij}\sum_{k>j}\omega_{jk}f_k \, .
\end{equation}
The second term removes the exact part of $\omega_{ij}$, while the last term changes only entries to its right.
Thus the next step uses the updated coefficient of $f_{j+1}$, and none of the entries already in $\dif\log$ form to the left need to be revisited.
Proceeding from the bottom row upwards, we obtain a unit upper-triangular transformation in finitely many steps, provided that the decomposition~\eqref{eq:mc_exact_log} exists at each step.

For a rational connection in a single variable $x$, partial fractions always give the decomposition~\eqref{eq:mc_exact_log}.
The polynomial part and all poles of order two or higher integrate to a rational function, while a simple pole contributes a constant multiple of $\dif\log(x-a)$.
Since each update preserves rationality, the entire transformation can be chosen rational.

\paragraph*{Several kinematic variables.}
The order of elimination becomes particularly important when several variables are involved.
Both terms on the right-hand side of Eq.~\eqref{eq:mc_exact_log} are closed, whereas flatness of the connection only implies
\begin{equation}
    \dif\omega_{ij}=\sum_{i<k<j}\omega_{ik}\wedge\omega_{kj} \, .
\end{equation}
The entries immediately above the diagonal are therefore closed, but an entry farther to the right need not be closed in the original basis.
For example, consider
\begin{equation}
    \begin{aligned}
        \dif f_1 &= f_2\,\dif x+f_3\left(x\,\dif\log y+\dif\log x\right) \, ,\\
        \dif f_2 &= f_3\,\dif\log y \, ,\qquad \dif f_3=0 \, .
    \end{aligned}
\end{equation}
The coefficient of $f_3$ in the first row has exterior derivative $\dif x\wedge\dif\log y$.
Removing the coupling to $f_2$ first gives
\begin{equation}
    \dif(f_1-xf_2)=f_3\,\dif\log x \, .
\end{equation}
Here the term $-x\,\dif f_2$ cancels precisely the contribution that prevented us from applying Eq.~\eqref{eq:mc_exact_log} directly to the original $(1,3)$ entry.

\paragraph*{Extracting the algebraic part.}
Under the MPL assumption of Section~\ref{subsubsec:31}, we expect the primitive of each closed algebraic one-form encountered in the recursion to involve iterated integrals of length at most one.
This motivates the decomposition in Eq.~\eqref{eq:mc_exact_log}, in which the primitive is the sum of an algebraic function and a linear combination of logarithms of algebraic functions with constant coefficients.
We verify this decomposition for each updated entry by differentiation.

In practice, we first choose a variable in which the denominators and square roots are particularly simple.
For instance, for a closed form $\omega_{ij}=A_s\,\dif s+A_t\,\dif t$, integrating in $s$ at fixed $t$ may give
\begin{equation}
    \int A_s\,\dif s=h(s,t)+\sum_\alpha c_\alpha\log W_\alpha(s,t)+C(t) \, .
\end{equation}
To recover the contribution from $C(t)$, we subtract the full differential of the known terms,
\begin{equation}
    \omega_{\mathrm{res}}=\omega_{ij}-\dif h
    -\sum_\alpha c_\alpha\,\dif\log W_\alpha \, .
\end{equation}
The remainder has no $\dif s$ component and is closed, so its $\dif t$ coefficient is independent of $s$.
Integrating this coefficient in $t$ gives the missing part of the primitive.
The same argument applies recursively to any number of variables.
Only the algebraic part of the full primitive enters the change of basis, with a minus sign.
The logarithmic terms supply the letters of the transformed connection.

The size of the original expression can be a poor guide to the difficulty of this integration.
In the examples we have considered, the algebraic integrands depend on up to four variables and have numerators up to degree seven with $\mathcal{O}(100)$ terms.
With a suitable choice for the order of integration variables, the required symbolic integrations turn out to be straightforward using standard computer algebra systems.

Finally, Eq.~\eqref{eq:mc_exact_log} determines $h_{ij}$ only up to an additive constant.
Changing this constant adds a constant multiple of a lower component to $\tilde f_i$ and preserves the $\dif\log$ form of a completed row.
Consequently, the $\dif\log$ form of the DEs alone does not guarantee that the individual components have uniform transcendental weight.
We use the boundary values to fix the remaining freedom in the basis so that each component has a definite weight consistent with its differential equation.

\section{Examples}
\label{sec:4}

In this Section we present several examples to illustrate our method.
Table~\ref{tab:mc_examples} summarizes the reductions from quasi-MCs to MCs using the information from the DEs and boundary conditions alone.
For each MI we start at the order given by Eq.~\eqref{eq:mi_pole_bound} and determine the highest order from the IBP reductions of the targets and closure under differentiation.
The ancillary files give the reductions and our conventions for the MIs, MCs and letters.

\begin{table}[htbp]
\centering
\begin{tabular}{lrrr}
\hline
Family & MIs & Initial quasi-MCs & MCs \\
\hline
Sunrise & 3 & 15 & 3 \\
Double box & 29 & 164 & 38 \\
Pentabox & 61 & 345 & 114 \\
Three-loop vertex & 60 & 507 & 79 \\
\hline
\end{tabular}
\caption{Reduction of the initial quasi-MCs to MCs using the DEs and boundary conditions.}
\label{tab:mc_examples}
\end{table}

\subsection{Two-loop massive sunrise}
\label{subsec:41}

\begin{figure}[htbp]
\centering
\begin{tikzpicture}[
    x=1.25cm,
    y=0.95cm,
    line cap=round,
    line join=round,
    every node/.style={font=\small},
    massive/.style={line width=1.2pt},
    massless/.style={line width=0.55pt},
    external/.style={->,>=stealth,line width=1.1pt}
]
\coordinate (l) at (-1.8,0);
\coordinate (r) at (1.8,0);

\draw[massive] (l)
    .. controls (-0.9,1.25) and (0.9,1.25) ..
    node[pos=0.5,above] {$D_1$} (r);
\draw[massless] (l) --
    node[pos=0.5,above] {$D_3$} (r);
\draw[massive] (l)
    .. controls (-0.9,-1.25) and (0.9,-1.25) ..
    node[pos=0.5,below] {$D_2$} (r);

\draw[external] (-3.1,0) --
    node[above] {$p$} (l);
\draw[external] (r) --
    node[above] {$p$} (3.1,0);

\fill (l) circle (1.2pt);
\fill (r) circle (1.2pt);
\end{tikzpicture}
\caption{The sunrise topology with $p^2=s$.
The two massive lines correspond to $D_1$ and $D_2$, and the massless line to $D_3$.}
\label{fig:massive_sunrise}
\end{figure}
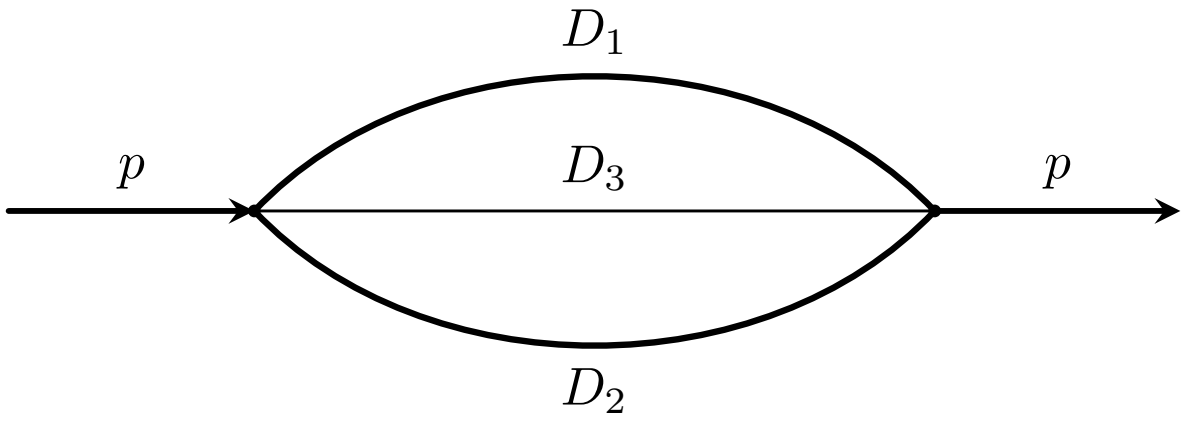

We first use the sunrise family in Fig.~\ref{fig:massive_sunrise} as a pedagogical example.
The topology has two equal internal masses $m=1$ and one massless propagator.
We take $s=p^2$ as the kinematic variable and denote by $F[a_1,\ldots,a_5]$ the integral with denominator $\prod_{j=1}^5 D_j^{a_j}$, where
\begin{equation}
    \begin{aligned}
        D_1 &= k_1^2-m^2, &
        D_2 &= k_2^2-m^2, &
        D_3 &= (k_1+k_2-p)^2, \\
        D_4 &= (k_1-p)^2-m^2, &
        D_5 &= (k_1+k_2)^2-m^2 \, .
    \end{aligned}
\end{equation}

\paragraph*{Targets and master integrals.}
With $D_4$ and $D_5$ as ISPs, the ten targets are
\begin{equation}\label{eq:sr_targets}
    F[1,1,1,-r_1,-r_2] \, ,\qquad
    r_1,r_2\in\mathbb Z_{\geq 0} \, ,\qquad r_1+r_2\leq 3 \, .
\end{equation}
A canonical basis for this family is well known.
To illustrate the reduction while the equations are still coupled, we choose the basis
\begin{equation}
    \vec{M} = \{F[1, 1, 0, 0, 0], \,
    F[1, 1, 1, 0, 0], \,
    F[1, 1, 1, 0, -1]\}^\mathrm{T} \, ,
\end{equation}
which satisfies the differential equation
\begin{equation}
    \partial_s \vec{M} = A \cdot \vec{M} \, ,
\end{equation}
where
\begin{equation}
    A=
    \begin{bmatrix}
    0 & 0 & 0 \\
    \frac{-1 + \epsilon}{(-4 + s)s} &
    \frac{1 + \epsilon - \epsilon s}{(-4 + s)s} &
    \frac{-3(-1 + \epsilon)}{(-4 + s)s} \\
    \frac{3(-1 + \epsilon)}{(-4 + s)s} &
    \frac{3 - 5\epsilon - \epsilon s}{(-4 + s)s} &
    \frac{1 - \epsilon + 2s - 2\epsilon s}{(-4 + s)s}
    \end{bmatrix} \, .
\end{equation}

\paragraph*{Reduction to three MCs.}
The IBP reductions of the ten targets require all three MIs through $\epsilon^0$.
Since $A$ is linear in $\epsilon$, these orders also suffice for closure under differentiation.
Starting at $\epsilon^{-4}$ gives 15 quasi-MCs.

At $s=0$ we can set the external momentum to zero.
With a common normalization factor $1/\Gamma(1+\epsilon)^2$ we obtain
\begin{equation}
    M_1(0)=\frac{1}{\epsilon^2(1-\epsilon)^2} \, ,\qquad
    M_2(0)=\frac{1}{\epsilon^2(1-\epsilon)(1-2\epsilon)} \, ,\qquad
    M_3(0)=M_1(0)-M_2(0) \, .
\end{equation}
The first two expressions follow from the product of two tadpoles and the two-loop vacuum integral with one massless line, respectively.
The last equality follows from $D_5=D_3-1$ at zero external momentum.

The vacuum integrals have at most double poles in $\epsilon$.
To see whether the coefficients of $\epsilon^{-4}$ and $\epsilon^{-3}$ also vanish for general $s$, we write $A=A_0(s)+\epsilon A_1(s)$.
Equation~\eqref{eq:quasi_expansion} then reads
\begin{equation*}
    \partial_s\vec{M}^{(k)}=A_0\vec{M}^{(k)}+A_1\vec{M}^{(k-1)} \, .
\end{equation*}
At $k=-4$ the equation is homogeneous and $\vec{M}^{(-4)}(0)=0$.
Since $A_0$ has a pole at the origin, we must check whether this boundary value fixes the solution.
For instance, all solutions $f(s)=c\,s$ of $s f'(s)=f(s)$ vanish at $s=0$.

The MIs are analytic at the origin.
If the first nonzero Taylor term of $\vec{M}^{(-4)}$ were $s^n\vec{v}$ with $n\geq 1$, multiplying the DE by $s$ and comparing terms of order $s^n$ would give
\begin{equation*}
    n\vec{v}=R\vec{v} \, ,\qquad
    R=\lim_{s\to 0}s A_0(s)=\frac14
    \begin{bmatrix}0&0&0\\1&-1&-3\\3&-3&-1\end{bmatrix} \, .
\end{equation*}
Thus $n$ would have to be a positive integer eigenvalue of the residue $R$.
Its eigenvalues are $0,-1,1/2$, so $\vec{M}^{(-4)}$ vanishes identically.
The equation at $k=-3$ is now homogeneous as well, and the same argument gives $\vec{M}^{(-3)}=0$.
This information can of course be obtained through the analysis of IR and UV divergences, but here we have derived it from the DEs and boundary conditions alone.

Once $\vec{M}^{(k-1)}$ is known, the difference of two solutions at order $k$ satisfies the same homogeneous equation.
The boundary value therefore fixes the analytic solution at each order.
At $k=-2$ the constant boundary vector $(1,1,0)^{\mathrm{T}}$ itself solves the DEs since $A_0(s)$ annihilates it for all $s$.
This gives seven vanishing coefficients in all and $M_2^{(-2)}=M_1^{(-2)}=1$.
The first row of $A$ vanishes, so the expansion of $M_1(0)$ also gives
\begin{equation}
    M_1^{(-1)}=2M_1^{(-2)} \, ,\qquad M_1^{(0)}=3M_1^{(-2)} \, .
\end{equation}

At $k=-1$ the inhomogeneous term is $A_1(s)(1,1,0)^{\mathrm{T}}$.
Starting from $\vec{M}^{(-1)}(0)=(2,3,-1)^{\mathrm{T}}$, we expand the last two components through $s^2$ and obtain the polynomials
\begin{equation}
    \begin{aligned}
        M_2^{(-1)} &= \left(3-\frac{s}{4}\right)M_1^{(-2)} \, ,\\
        M_3^{(-1)} &= \left(-1+\frac{3s}{4}-\frac{s^2}{12}\right)M_1^{(-2)} \, .
    \end{aligned}
\end{equation}
Substitution shows that both polynomials solve the DEs for arbitrary $s$.
Only the finite parts of $M_2$ and $M_3$ remain to be determined.
We keep the constant $M_1^{(-2)}$ as a third MC so that their equations remain homogeneous.
We thus have
\begin{equation}
  \vec{\mathcal C}=(a_1,a_2,a_3)^{\mathrm T}
  =\left(M_3^{(0)},M_2^{(0)},M_1^{(-2)}\right)^{\mathrm T}\, ,
\end{equation}
with boundary values
\begin{equation}
   \vec{\mathcal C}(0)=(-4,7,1)^{\mathrm T}\, .
\end{equation}
Inserting the relations above into the equations at order $\epsilon^0$ gives
\begin{equation}\label{eq:sr_reduced}
    \partial_s\vec{\mathcal{C}}=\mathcal{A}\vec{\mathcal{C}} \, ,\qquad
    \mathcal{A}=\frac{1}{s(s-4)}
    \begin{bmatrix}
        1+2s & 3 & (s^3-7s^2-3s-102)/6 \\
        3 & 1 & (s-1)(s-10)/2 \\
        0 & 0 & 0
    \end{bmatrix} \, .
\end{equation}

\paragraph*{Reduction of the coupled block.}
Set $\rho=\sqrt{s(4-s)}$.
The dual system for the upper-left $2\times 2$ block of Eq.~\eqref{eq:sr_reduced} admits the algebraic solution $\vec{v}=(s-1,1)^{\mathrm{T}}/[(4-s)^2\rho]$.
Following Section~\ref{subsubsec:32}, we replace $a_2$ by
\begin{equation}
    b_2=\frac{(s-1)a_1+a_2}{(4-s)^2\rho} \, .
\end{equation}
The derivative of $b_2$ now depends only on the constant $a_3$.
Separating the exact differential as in Section~\ref{subsec:off_diagonal}, we find
\begin{equation}
    \dif b_2=\left(\frac{\dif s}{6\rho}-\dif h\right)a_3 \, ,\qquad
    h=\frac{(s-6)(44-36s+13s^2)}{24(4-s)^2\rho} \, .
\end{equation}
We therefore set $g_2=b_2+h a_3$ and $g_3=a_3$.
Since $-a_1(0)+a_2(0)-11a_3(0)=0$, the numerator of $g_2$ vanishes at least linearly in $s$.
Dividing by $\rho$ then gives $g_2=\mathcal{O}(\sqrt{s})$.

\paragraph*{The remaining row.}
Multiplying $a_1$ by $s$ removes the diagonal entry $-1/s$ of the transformed connection.
In terms of $g_2$ and $g_3$ the first equation becomes
\begin{equation}
    \partial_s(sa_1)=-3(4-s)\rho\,g_2
    +\left(-4+\frac{174s-35s^2}{24}\right)g_3 \, .
\end{equation}
To isolate the term proportional to $1/\rho$, we use $\partial_s[(s-6)(s-1)\rho]=-3(4-s)\rho+12/\rho$ and subtract $(s-6)(s-1)\rho\,g_2$ from $sa_1$.
Differentiating $g_2$ in this term changes the coefficient of $g_3$ to $-5+(202s-39s^2)/24$.
Integrating this polynomial and fixing the constant by $g_1(0)=0$ gives
\begin{equation}
    g_1=sa_1-(s-6)(s-1)\rho\,g_2
    +\frac{s(120-101s+13s^2)}{24}\,g_3 \, .
\end{equation}
Collecting the three components, we obtain $\vec{g}=T\vec{\mathcal{C}}$ with
\begin{equation}
    T=\frac{1}{(4-s)^2}
    \begin{bmatrix}
        3(s+2) & -(s-6)(s-1) & 66-62s+8s^2 \\
        (s-1)/\rho & 1/\rho & (s-6)(44-36s+13s^2)/(24\rho) \\
        0 & 0 & (4-s)^2
    \end{bmatrix} \, .
\end{equation}
The canonical system involves just one letter,
\begin{equation}
    \dif\vec{g}=
    \begin{bmatrix}
        0 & -12 & 0 \\
        0 & 0 & 1/6 \\
        0 & 0 & 0
    \end{bmatrix}
    \frac{\dif s}{\rho}\,\vec{g} \, ,\qquad
    \frac{\dif s}{\rho}=-i\,\dif\log z \, ,\qquad
    z=\frac{\sqrt{4-s}+i\sqrt{s}}{\sqrt{4-s}-i\sqrt{s}} \, .
\end{equation}
Choosing the branch with $\log z=0$ at $s=0$ and integrating from $\vec{g}(0)=(0,0,1)^{\mathrm{T}}$, we obtain
\begin{equation}
    g_1=\log^2 z \, ,\qquad g_2=-\frac{i}{6}\log z \, ,\qquad g_3=1 \, .
\end{equation}
Inverting $T$ and expanding the IBP reductions through the finite part gives all ten integrals in Eq.~\eqref{eq:sr_targets}.

\subsection{Outer-massive planar double-box}
\label{subsec:42}

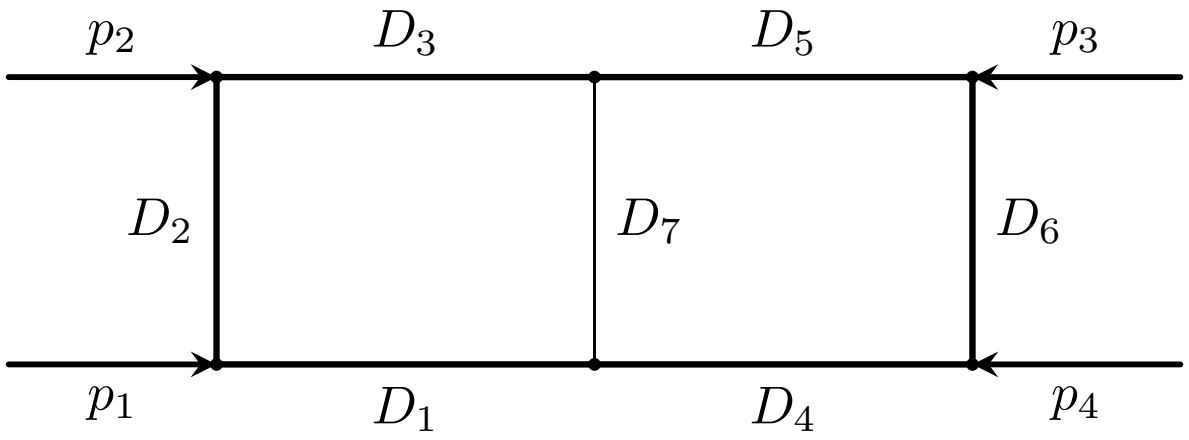
\begin{figure}[htbp]
\centering
\begin{tikzpicture}[
    x=1.25cm,
    y=0.95cm,
    line cap=round,
    line join=round,
    every node/.style={font=\small},
    massive/.style={line width=1.2pt},
    massless/.style={line width=0.55pt},
    external/.style={->,>=stealth,line width=1.1pt}
]
\coordinate (a) at (-2,-1);
\coordinate (b) at (-2,1);
\coordinate (c) at (0,1);
\coordinate (d) at (2,1);
\coordinate (e) at (2,-1);
\coordinate (f) at (0,-1);

\draw[massive] (a) -- node[below] {$D_1$} (f);
\draw[massive] (b) -- node[left] {$D_2$} (a);
\draw[massive] (c) -- node[above] {$D_3$} (b);
\draw[massive] (f) -- node[below] {$D_4$} (e);
\draw[massive] (d) -- node[above] {$D_5$} (c);
\draw[massive] (e) -- node[right] {$D_6$} (d);
\draw[massless] (f) -- node[right] {$D_7$} (c);

\draw[external] (-3.1,-1) --
    node[below] {$p_1$} (a);
\draw[external] (-3.1,1) --
    node[above] {$p_2$} (b);
\draw[external] (3.1,1) --
    node[above] {$p_3$} (d);
\draw[external] (3.1,-1) --
    node[below] {$p_4$} (e);

\foreach \v in {a,b,c,d,e,f}
    \fill (\v) circle (1.2pt);
\end{tikzpicture}
\caption{The outer-massive planar double-box topology. All external
momenta are incoming with $p_4=-(p_1+p_2+p_3)$. Propagators
$D_1,\ldots,D_6$ have mass $m=1$ and $D_7$ is massless.}
\label{fig:outer_massive_double_box}
\end{figure}

For the two-loop outer-massive planar double box in Fig.~\ref{fig:outer_massive_double_box}, a canonical basis and a $\dif\log$ integrand construction are also available in the literature~\cite{Caron-Huot:2014lda, Chen:2022lzr}.
We choose MIs that leave coupled diagonal blocks on the maximal cuts to illustrate how to reduce these blocks simultaneously in $s$ and $t$.
We define
\begin{equation}
    F[a_1,\ldots,a_9] =
    \frac{1}{\Gamma(1+\epsilon)^2}
    \prod_{i=1}^2 \left(
    \int \frac{\dif^d l_i}{i \pi^{\frac{d}{2}}}
    \right)
    \frac{1}{D_1^{a_1} \cdots D_9^{a_9}} \, ,
\end{equation}
where the external momenta are massless and incoming, with $2p_1\cdot p_2=s$, $2p_2\cdot p_3=t$ and $2p_1\cdot p_3=-(s+t)$.
We set $m=1$ and use the propagators and ISPs
\begin{equation}
    \begin{aligned}
        D_1 &= l_1^2-m^2, &
        D_2 &= (l_1-p_1)^2-m^2, &
        D_3 &= (l_1-p_1-p_2)^2-m^2, \\
        D_4 &= l_2^2-m^2, &
        D_5 &= (l_2-p_1-p_2)^2-m^2, &
        D_6 &= (l_2-p_1-p_2-p_3)^2-m^2, \\
        D_7 &= (l_1-l_2)^2, &
        D_8 &= (l_1-p_1-p_2-p_3)^2-m^2, &
        D_9 &= (l_2-p_1)^2-m^2 \, .
    \end{aligned}
\end{equation}
We write the $\epsilon^k$ Laurent coefficient of $F[a_1,\ldots,a_9]$ as $F(k, \{a_1,\ldots,a_9\})$.

\paragraph*{Targets and Laurent orders.}
We compute the ten top-sector integrals
\begin{equation}
    F[1,1,1,1,1,1,1,-r_1,-r_2] \, ,\qquad
    r_1,r_2\in\mathbb{Z}_{\geq 0} \, ,\qquad r_1+r_2\leq 3
\end{equation}
through $\epsilon^0$, keeping both members of each pair related by $r_1\leftrightarrow r_2$.
Of the 29 MIs, three belong to the top sector, for which we choose $(r_1,r_2)=(0,0),(0,1),(1,1)$.
The IBP reductions and closure under differentiation in $s$ and $t$ require two MIs through $\epsilon^{-1}$, six through $\epsilon^0$ and the remaining 21 through $\epsilon^1$.
Starting at $\epsilon^{-4}$ gives $2\times 4+6\times 5+21\times 6=164$ quasi-MCs.
The ancillary files list the orders for each MI.

\paragraph*{Boundary conditions and vanishing coefficients.}
We again choose the origin as the boundary point, since the integrals are analytic there and their values are particularly simple.
At zero external momenta all massive denominators on the same loop coincide.
Let $a=a_1+a_2+a_3+a_8$ and $b=a_4+a_5+a_6+a_9$.
For $a_7=0$ we obtain a product of one-loop tadpoles.
For $a_7=1$ and $a,b>0$, integrating the Schwinger parameter of the massless line gives
\begin{equation}
 \left.F[a_1,\ldots,a_9]\right|_{s=t=0}
 =\frac{(-1)^{a+b+1}\Gamma(a-1+\epsilon)\Gamma(b-1+\epsilon)}
 {\Gamma(a)\Gamma(b)\Gamma(1+\epsilon)^2(1-\epsilon)(a+b-3+2\epsilon)} \, .
\end{equation}
If $a$ or $b$ vanishes, one loop is scaleless.
For instance, in $F[1,0,0,0,1,0,1,0,-1]$ the numerator $D_9$ cancels $D_5$ at zero external momenta.
This cancellation no longer occurs for general external momenta.

Expanding the vacuum integrals, we find that 101 of the 164 quasi-MCs vanish at the origin.
To see which of them vanish for general $s$ and $t$, we expand along lines $t=zs$ as in Section~\ref{sec:boundary_relations}.
For the vector $\vec{f}$ of quasi-MCs the DE along such a line reads
\begin{equation}
    s\frac{\mathrm{d}\vec{f}}{\mathrm{d}s}
    = M(s,z)\vec{f} \, ,\qquad
    M(s,z)=s\left[\mathcal{A}_s(s,zs)+z\mathcal{A}_t(s,zs)\right] \, .
\end{equation}
Some entries of $M$ still have poles at $s=0$.
For instance, a term $f_j/s$ would couple the equation at order $s^n$ to the as yet unknown coefficient of $s^{n+1}$ in $f_j$.
To obtain a recursion in ascending powers of $s$, we set $h_i=s^{w_i}f_i$.
The product rule gives $s\,\dif\vec{h}/\dif s=B\vec{h}$.
The entries of $B$ and the condition for their regularity at $s=0$ are
\begin{equation}
    B_{ij}=w_i\delta_{ij}+s^{w_i-w_j}M_{ij} \, ,\qquad
    \operatorname{ord}_{s=0}M_{ij}+w_i-w_j\geq 0
    \quad (M_{ij}\ne 0) \, .
\end{equation}
Starting with all $w_i=0$ and increasing $w_i$ whenever the inequality fails gives $w_i\in\{0,1,2\}$.
Writing $B=\sum_{m\geq 0}B_m s^m$ and $\vec{h}=\sum_{n\geq 0}\vec{h}_n s^n$, we obtain
\begin{equation*}
    (nI-B_0)\vec{h}_n=\sum_{m=1}^n B_m\vec{h}_{n-m} \, ,\qquad n\geq 1 \, .
\end{equation*}
The eigenvalues of $B_0$ are $0,-1,-2,\pm 1/2,-3/2$, so $nI-B_0$ is invertible at every step.
We start with $h_i(0)=f_i(0,0)$ for $w_i=0$ and $h_i(0)=0$ otherwise.
For $w_i>0$ we check that the recursion gives $h_i=s^{w_i}f_i(0,0)+\mathcal{O}(s^{w_i+1})$.

On each of the lines $z=2,5,7$, 22 of the 101 components acquire nonzero terms by order $s^3$.
For instance, the coefficient of $\epsilon^{-2}$ in the integral with numerator $D_9$ above starts with $-s/4$.
For the other 79 components the first 32 Taylor coefficients vanish on all three lines.
We set these components to zero and check the resulting reduction below.
These zeros include all four pole coefficients of the scalar integrals with denominators $D_1D_2D_4D_6D_7$ and $D_1D_2D_4D_5D_7$.
Since we need only their pole terms, both MIs drop out.

This leaves 85 components, with $16,21,27,21$ at orders $-2,-1,0,1$, respectively.
Setting the derivatives of the 79 vanishing coefficients to zero gives 37 distinct nontrivial equations of rank 31.
The next two rounds of differentiation yield six new independent relations and then one more, leaving $85-31-6-1=47$ components.
The product of two tadpoles contributes four constants $1,2,3,4$ at orders $-2,-1,0,1$.
As in the sunrise example we keep only the first, leaving a closed system of 44 components.

\paragraph*{Relations with kinematic dependence.}
We now search for relations among these 44 components using the polynomial ansatz of Section~\ref{sec:boundary_relations}.
We use the first 180 Taylor coefficients on the 24 lines $t=zs$ with $z=1,\ldots,24$ and solve the linear systems modulo $10000019$ and $10000079$.
For total degree bounds $D=1,\ldots,6$, the candidate rows evaluated at $(s,t)=(13,29)$ have ranks $1,2,4,4,5,5$, respectively, in both fields.
We reconstruct five independent rows over the rationals.
For instance, the relation at $D=1$ reads
\begin{equation}
    \begin{aligned}
        0={}&16(s-1)F(-1,\{1,1,1,1,0,0,0,0,0\})+8F(0,\{1,0,0,0,1,0,1,0,0\})\\
           &+4(s+2)F(-1,\{1,0,1,1,0,0,0,0,0\})+(s-72) \, ,
    \end{aligned}
\end{equation}
where the last term comes from $F(-2,\{1,0,0,1,0,0,0,0,0\})=1$.

To see whether there are further relations, we first eliminate five components and repeat the search on a single line.
The advantage is that the number of unknown coefficients per component now grows only linearly with the degree.
Using 420 terms on the line $t=23s$, we find a relation of degree eight involving 17 of the remaining 39 components.
We can thus restrict the search on other lines to these 17 components.

To reconstruct a polynomial relation in $s$ and $t$ we must account for two ambiguities.
If the lowest homogeneous part of the row has degree $h$, setting $t=zs$ introduces a common factor $s^h$ which drops out of the univariate relation.
The overall normalization can also vary from line to line.
We therefore write
\begin{equation}
    p_i(s,zs)=s^h\sum_{j=0}^8 s^j P_{ij}(z) \, ,\qquad
    \deg P_{ij}\leq h+j \, .
\end{equation}
Using 210 terms on each of the 28 lines with $z=2,\ldots,29$, we solve for a common normalization of the 17 polynomials on each line by imposing these degree bounds in $z$.
We find a solution for $h=6$ and reconstruct a sixth relation of total degree 14.
This leaves 38 MCs.
Note again that this reduction does not require a detailed analysis of the singularity structure of the individual integrals.
We have checked that the relations obtained from finite integrals provide no additional independent constraints at this stage.

\paragraph*{Checking the reduction.}
We verify Eq.~\eqref{eq:embedding_check} for the full $164\times 38$ reduction matrix $\mathcal{E}$ exactly in $s$ and $t$.
Thus $\vec{f}=\mathcal{E}\vec{\mathcal{C}}$ solves the original DEs whenever $\vec{\mathcal{C}}$ solves the reduced ones.
To check the boundary values we again rescale the components by powers of $s$ along a generic line $t=zs$.

For the 38 MCs the only positive integer eigenvalue of the new $B_0$ is one.
Hence $I-B_0$ is singular and the boundary values alone no longer fix the linear term.
We take this term from the Taylor series of the original 164 components.
The matrix expressing $\vec{f}$ in terms of the rescaled MCs has poles of order up to three.
To recover the constant terms of $\vec{f}$ we therefore compute the quadratic and cubic terms from the reduced DEs.
All negative powers cancel in the product and the constant terms reproduce the 164 vacuum values.
Uniqueness of the original Taylor expansion then verifies the reduction.

\paragraph*{Coupled diagonal blocks.}
In a common block-upper-triangular ordering for $s$ and $t$, the six relations reduce the number of coupled diagonal blocks from ten to seven.
The 38-dimensional system contains 21 $1 \times 1$ blocks, four $2 \times 2$ blocks and three $3 \times 3$ blocks.
The five-propagator sector $\{D_1,D_2,D_3,D_6,D_7\}$ provides the $3\times 3$ example of Section~\ref{subsubsec:33}.
Its three MCs occupy rows 24--26 of the 38-component basis,
\begin{equation}\label{eq:db_cut_mc_vector}
\vec{\mathcal{M}}_{[3]}=
\begin{bmatrix}
    F(0,\{1,1,1,0,0,1,1,0,-1\}) \\
    F(0,\{1,1,1,0,0,1,1,0,0\}) \\
    F(0,\{1,1,1,0,0,1,1,-1,0\})
\end{bmatrix} \, .
\end{equation}
In this ordering, the homogeneous part of the block has precisely the connection matrices in Eqs.~\eqref{eq:db_As} and~\eqref{eq:db_At} of Section~\ref{subsubsec:33}.
Applying the transformation~\eqref{eq:db_X} to $\vec{\mathcal{M}}_{[3]}$ gives the matrices in Eqs.~\eqref{eq:db_Bs} and~\eqref{eq:db_Bt}, which become upper triangular upon interchanging the first two components.

We treat all coupled blocks from the bottom upwards, using either the dual system or the rational Riccati ansatz.
Rescaling the resulting scalar blocks makes both connection matrices strictly upper triangular.

\paragraph*{Alphabet and solution.}
The remaining off-diagonal entries are straightforward to treat using the recursive procedure of Section~\ref{subsec:off_diagonal}.
At each step we separate the exact differential from the logarithmic terms and remove it by a change of basis.
This brings the 38-component system into canonical $\dif\log$ form in both $s$ and $t$.
Following Ref.~\cite{Caron-Huot:2014lda}, we set $u=-4/s$ and $v=-4/t$ and define
\begin{equation}
    \beta_u=\sqrt{1+u} \, ,\quad
    \beta_v=\sqrt{1+v} \, ,\quad
    \beta_{uv}=\sqrt{1+u+v} \, ,\quad
    \beta=\sqrt{(4+v)^2+16u} \, .
\end{equation}
Writing $R(a,b)=(a+b)/(a-b)$, we obtain the following 15 letters for the canonical system of the 38 MCs,
\begin{equation}
\begin{aligned}
 \mathbb A=\big\{&
 u,\,v,\,1+u,\,1+v,\,u+v,\,1+u+v,\\
 &R(\beta_u,1),\,R(\beta_v,1),\,R(\beta_{uv},1),\,
 R(\beta_{uv},\beta_u),\,R(\beta_{uv},\beta_v),\\
 &R(4-v,\beta),\,R(4+v,\beta),\\
 &R(4\beta_u,\beta)\,R((4+v)\beta_u,\beta),\,
 R(4\beta_{uv},\beta)\,R((4-v)\beta_{uv},\beta)\big\} \, .
\end{aligned}
\end{equation}
To determine the boundary values of the canonical basis $\vec{g}=X\vec{\mathcal{C}}$, we use the same local expansion about the origin.
Since some entries of $X$ are singular at the origin, we expand the product $X\vec{\mathcal{C}}$ along a generic line $t=zs$ before taking the limit.
All components of positive weight vanish, while the weight-zero component is the leading coefficient of the product of two tadpoles.
We thus obtain
\begin{equation}\label{eq:db_canonical_boundary}
    \lim_{s\to 0^-}\vec{g}(s,zs)=(0,\ldots,0,1)^{\mathrm{T}} \, ,\qquad z>0 \, .
\end{equation}
Integrating from this boundary gives the MCs as iterated integrals over the above alphabet through weight four for the finite parts and weight five for the $\epsilon^1$ coefficients, in agreement with Ref.~\cite{Caron-Huot:2014lda}.

\subsection{Two-loop five-point massless planar pentabox}
\label{subsec:43}

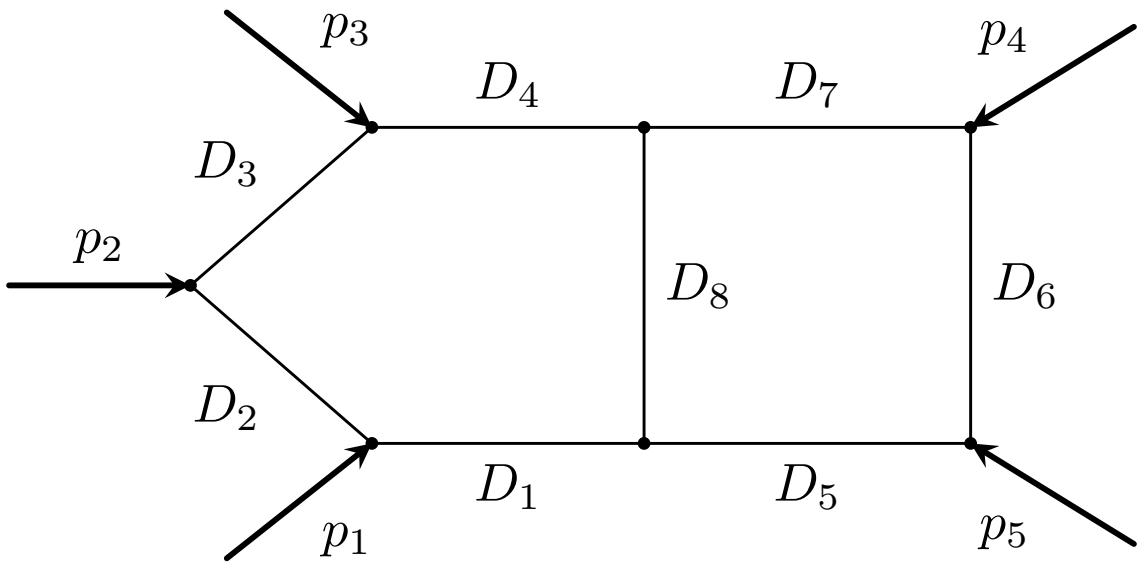
\begin{figure}[htbp]
\centering
\begin{tikzpicture}[
    x=1.2cm,
    y=0.95cm,
    line cap=round,
    line join=round,
    every node/.style={font=\small},
    massless/.style={line width=0.55pt},
    external/.style={->,>=stealth,line width=1.1pt}
]
\coordinate (a) at (-2.3, 0);
\coordinate (b) at (-1.3, -1.1);
\coordinate (c) at (-1.3, 1.1);
\coordinate (d) at (0.2, 1.1);
\coordinate (e) at (0.2, -1.1);
\coordinate (f) at (2.0, 1.1);
\coordinate (g) at (2.0, -1.1);

\draw[massless] (e) -- node[below]       {$D_1$} (b);
\draw[massless] (b) -- node[below left]  {$D_2$} (a);
\draw[massless] (a) -- node[above left]  {$D_3$} (c);
\draw[massless] (c) -- node[above]       {$D_4$} (d);
\draw[massless] (d) -- node[right]       {$D_8$} (e);
\draw[massless] (d) -- node[above]       {$D_7$} (f);
\draw[massless] (f) -- node[right]       {$D_6$} (g);
\draw[massless] (g) -- node[below]       {$D_5$} (e);

\draw[external] (-2.1, -1.9) -- node[below right] {$p_1$} (b);
\draw[external] (-3.3, 0)    -- node[above]       {$p_2$} (a);
\draw[external] (-2.1, 1.9)  -- node[above right] {$p_3$} (c);
\draw[external] (2.9, 1.8)   -- node[above left]  {$p_4$} (f);
\draw[external] (2.9, -1.8)  -- node[below left]  {$p_5$} (g);

\foreach \v in {a,b,c,d,e,f,g}
    \fill (\v) circle (1.2pt);
\end{tikzpicture}
\caption{The two-loop five-point massless planar pentabox topology,
with all external momenta incoming and massless.}
\label{fig:pentagon_box}
\end{figure}

For the massless planar pentabox in Fig.~\ref{fig:pentagon_box} we have four independent kinematic variables.
In this example we can choose the MIs such that there are no coupled diagonal blocks in the coefficient equations.
We use this family to illustrate how to find relations when the boundary conditions are known numerically and how to treat the off-diagonal entries in the presence of a square root.
The five incoming momenta satisfy $p_i^2=0$ and $\sum_{i=1}^5 p_i=0$.
We use $x_i=(p_i+p_{i+1})^2$ with $p_6=p_1$ and fix the overall scale by setting $x_5=1$.
We define the pentabox integrals by
\begin{equation}
    F[a_1,\ldots,a_{11}] =
    e^{2(\gamma_E - i\pi)\epsilon}
    \prod_{l=1}^2 \left( \int \frac{\dif^d k_l}{i \pi^{d/2}} \right)
    \prod_{j=1}^{11} \frac{1}{(D_j + i0)^{a_j}} \, ,
\end{equation}
with eight propagators and three ISPs
\begin{align}
        D_1 &= k_1^2, &
        D_2 &= (k_1-p_1)^2, &
        D_3 &= (k_1-p_1-p_2)^2, \nonumber \\
        D_4 &= (k_1-p_1-p_2-p_3)^2, &
        D_5 &= k_2^2, &
        D_6 &= (k_2+p_1+p_2+p_3+p_4)^2, \nonumber \\
        D_7 &= (k_2+p_1+p_2+p_3)^2, &
        D_8 &= (k_1+k_2)^2, &
        D_9 &= (k_1-p_1-p_2-p_3-p_4)^2, \nonumber \\
        D_{10} &= (k_2+p_1)^2, &
        D_{11} &= (k_2+p_1+p_2)^2 \, .
\end{align}

\paragraph*{Choice of MIs and target integrals.}
We choose a canonical basis on the maximal cut of each sector and include the corresponding normalization factors $N_i$ in the definitions of the 61 MIs,
\begin{equation}
    M_i(x,\epsilon)=N_i(x)\,F[a_{i,1},\ldots,a_{i,11}]
    =\sum_k\epsilon^k M_i^{(k)}(x) \, .
\end{equation}
We denote the scalar integral in this equation by $F_i$ and its Laurent coefficients by $F_i^{(k)}$.
The ancillary files list all 61 pairs $(F_i,N_i)$.
For the lower sectors used below we have
\begin{equation}
    \begin{aligned}
        N_1&=1 \, , & N_2&=x_2 \, , & N_5&=N_8=x_4 \, , & N_9&=x_2-x_4 \, ,\\
        N_{11}&=x_2-1 \, , & N_{14}&=x_4^2 \, , & N_{16}&=x_2-x_4-1 \, .
    \end{aligned}
\end{equation}
Other normalization factors involve the square root of the five-point Gram determinant.
For instance, $N_{47}=x_1 x_2 x_3 x_4/r$, where $r=\sqrt{\Delta}$ and
\begin{align}
    \Delta &= \det(2p_i\cdot p_j)_{i,j=1}^4 \nonumber
    \\
    &= 2x_1 x_2 x_3(1-x_2) - 2x_1 x_4(1-x_2-x_3)
    + 2x_2 x_3 x_4(1+x_1-x_3) \nonumber
    \\
    &\quad + x_1^2(1-x_2)^2 + x_2^2 x_3^2 + x_4^2(1-x_3)^2 \,.
\end{align}
With this choice the coefficient equations are strictly upper triangular in a common ordering for all four variables.

We target all top-sector integrals with no dots and numerator rank at most three.
With three ISPs, these conditions select 20 integrals,
\begin{equation}
    F[1,1,1,1,1,1,1,1,-r_1,-r_2,-r_3] \, ,\qquad
    r_i\geq 0 \, ,\quad r_1+r_2+r_3\leq 3 \, .
\end{equation}
The IBP reductions of these targets through $\epsilon^0$ and closure under differentiation determine the required Laurent orders.
The three top-sector MIs are retained through $\epsilon^0$.
Of the 58 lower-sector MIs, 26 are retained through $\epsilon^0$, 24 through $\epsilon^1$ and eight through $\epsilon^2$.
Starting at $\epsilon^{-4}$ for all 61 MIs, we thus obtain $29\times 5+24\times 6+8\times 7=345$ quasi-MCs.

\paragraph*{Reduction to 114 MCs.}
The highest order $u_i$ needed for $M_i$ varies from zero to two.
To group together coefficients that enter the same equations, we count down from $u_i$ and assign $M_i^{(k)}$ the label $w=4+k-u_i$.
Thus the highest order has $w=4$ for every MI.
In the DEs a derivative at a given $w$ involves only coefficients at $w$ and $w-1$.
In particular, the coefficients with $w<0$ form a closed subsystem.
There are two such coefficients for each MI kept through $\epsilon^2$ and one for each MI kept through $\epsilon^1$.
All $2\times 8+24=40$ boundary values vanish at the symmetric point $P=(1,1,1,1)$.
Since the DEs are strictly upper triangular, we can start from the last row and conclude successively that all 40 coefficients vanish identically.
This leaves 61 coefficients for each $w=0,\ldots,4$.

For the remaining 305 coefficients we follow Section~\ref{sec:boundary_relations} and look for rational relations among the boundary values at $P$.
This allows us to proceed before we know which transcendental constants occur at weight four.
We evaluate the scalar integrals at $P$ with \texttt{AMFlow}~\cite{Liu:2022chg} to about 35 digits and include the factors $N_i$.
For rows with a factor $1/r$ in $N_i$ we expand $r M_i$ instead.
This keeps the prefactors rational at $P$ and adds a diagonal term $\dif\log r=\dif\log\Delta/2$ to the DEs.

Starting with $1,\zeta_2,\zeta_3$ and $\zeta_4$, we use \texttt{LatticeReduce} in \textit{Mathematica} to search for integer relations between each boundary value and the constants already available.
Whenever we find no relation, we add the value to the list and subsequently check for relations among the entries of the list.
This gives a boundary vector of the form~\eqref{eq:boundary_constants} with nine constants, which we treat as formal parameters.
We further verify the integer relations thus obtained using boundary values computed to a higher numerical precision.
As we will see in Appendix~\ref{app:pb_boundary}, some of these constants involve logarithms and polylogarithms with arguments in $\mathbb{Q}(\sqrt{5})$.
However, we do not need to identify them explicitly at this stage.

We generate the Taylor series along $\bm{x}=P+\lambda\bm{v}$ by working upwards from the last row of the DEs.
Some matrix entries have poles at $P$, and we check that all negative powers of $\lambda$ cancel in each derivative.
We then divide out the prefactors to recover the scalar coefficients.
For instance, $F_9=F[0,2,0,0,1,0,1,1,0,0,0]$ enters with $N_9=x_2-x_4$, so that
$M_9^{(k)}=\lambda(v_2-v_4)F_9^{(k)}$.
For $v_2\ne v_4$ we thus obtain $F_9^{(k)}(P)$ from the linear term of $M_9^{(k)}$.
We keep one extra Taylor order for each such simple zero of the prefactor.

In four variables the number of unknowns in Eq.~\eqref{eq:local_relation_ansatz} grows rapidly with $D$.
We therefore search for relations on each line separately and recover the dependence on the four variables by rational interpolation.
For each $w$ our ansatz on a line reads
\begin{equation}
    \sum_{i,k} p_{ik}(\lambda)\,F_i^{(k)}(P+\lambda\bm{v})=0 \, ,\qquad
    \deg p_{ik}\leq 7 \, .
\end{equation}
We match the first 510 Taylor coefficients for each of 1500 directions modulo the prime $1000000007$.
To reduce the size of the linear systems we assign random values in the finite field to the nine constants independently on each line.
The resulting bases of polynomial relations can differ from line to line.
To compare them we evaluate the polynomial rows $(p_{ik})$ at $\lambda=1$ and bring the matrices to reduced row echelon form with a common choice of pivots.
In this way the same matrix entry on different lines gives samples of a single rational function at $\bm{x}=P+\bm{v}$.
Only the polynomials are evaluated at $\lambda=1$, so the Taylor series need not converge there.

We allow total degrees up to eight in both numerators and denominators and reconstruct the coefficients over the rationals.
For $w=0,1,2,3,4$ we find $60,57,46,24,4$ independent relations, respectively.
These 191 relations include 39 further vanishing coefficients, bringing the total to $40+39=79$.
We are left with $345-40-191=114$ MCs.

We recover the same relations on ten further lines and verify Eq.~\eqref{eq:embedding_check} exactly in all four variables.
Since the reduction matrix for the scalar coefficients has simple poles at $P$ along a generic line, we keep the linear terms of the scalar MCs.
For each of the nine constants separately we check that the poles cancel and the constant terms reproduce all 345 entries of the fitted boundary vector.

\paragraph*{Exploiting the singularity structure.}
In the above reduction we have used numerical boundary values for all 61 MIs.
It is interesting to investigate to what extent we can reduce the amount of boundary information needed by exploiting the singularity structure of the integrals.

We first determine the leading Laurent orders as in Section~\ref{sec:singularity_structure}.
This accounts for 78 of the 79 vanishing coefficients.
The exception is $M_1^{(-1)}$, since $M_1^{(-2)}\ne 0$.
Setting the derivatives of the 78 omitted coefficients to zero gives 19 independent relations among the remaining 267 coefficients.
Differentiation gives three more.
This leaves a closed system of 245 quasi-MCs and hence $245-114=131$ relations to find.

We then use IR-finite integrals in $6-2\epsilon$ and $8-2\epsilon$ dimensions.
After UV subtraction we express the resulting pole constraints in the original family by dimensional recurrence and IBP reduction.
This gives 117 independent relations, and differentiation in all four variables adds ten more.
Only four relations are now needed to reduce the remaining 118 coefficients to 114 MCs.

To find them we turn to the lower sectors, where we can obtain boundary values by direct integration.
Within the 118-dimensional system the following 14 coefficients form a closed subsystem depending only on $x_2$ and $x_4$,
\begin{equation}
    \{M_{1}^{(k)}\}_{k=-2}^{1},\; \{M_{2}^{(k)}\}_{k=-1}^{0},\;
    \{M_{5}^{(k)}\}_{k=-1}^{1},\; M_{8}^{(-1)},\; M_{9}^{(-1)},\;
    M_{11}^{(-1)},\; M_{14}^{(1)},\; M_{16}^{(-2)} \, .
\end{equation}
At $P$ the boundary data for this subsystem are
\begin{equation}\label{eq:pb_lower_boundary}
 \begin{aligned}
 \epsilon^2 M_i(P,\epsilon)
    &=1-\zeta_2\epsilon^2-\tfrac{32}{3}\zeta_3\epsilon^3+\mathcal{O}(\epsilon^4)
       \quad (i=1,2,5) \, ,\\
 M_{8}^{(-1)}(P)&=-\tfrac14\zeta_2 \, ,\quad
 M_{9}^{(-1)}(P)=M_{11}^{(-1)}(P)=0 \, ,\\
 M_{14}^{(1)}(P)&=-\tfrac{14}{3}\zeta_3 \, ,\quad
 M_{16}^{(-2)}(P)=-\zeta_2 \, .
 \end{aligned}
\end{equation}
The two zeros in the second line follow from $N_9(P)=N_{11}(P)=0$ and the finiteness of the corresponding scalar coefficients at $P$.

We apply the local expansion of Section~\ref{sec:boundary_relations} along the six lines $x_2=1+\lambda$, $x_4=1+z\lambda$ with $z\in\{-2,-1,2,3,4,5\}$.
With $N_9=(1-z)\lambda$ and $N_{11}=\lambda$ included, the DEs have at most a simple pole at $\lambda=0$.
The strictly upper-triangular residue has only zero eigenvalues, so the boundary values fix every Taylor coefficient.
Expanding through $\lambda^{28}$ and matching the coefficients of $1$, $\zeta_2$ and $\zeta_3$ separately, we find four independent combinations that vanish to this order,
\begin{equation}\label{eq:pentabox_boundary_rows}
 \begin{aligned}
 R_1 &= M_{1}^{(-1)} \, ,\\
 R_8 &= M_{8}^{(-1)}+\tfrac14 M_{5}^{(0)}-\tfrac12 M_{1}^{(0)} \, ,\\
 R_{14} &= M_{14}^{(1)}-M_{5}^{(1)}+\tfrac9{16}M_{1}^{(1)} \, ,\\
 R_{16} &= M_{16}^{(-2)}+2M_{11}^{(-1)}+2M_{9}^{(-1)}
 -\tfrac14 M_{5}^{(0)}+\tfrac34 M_{2}^{(0)}-\tfrac32 M_{1}^{(0)} \, .
 \end{aligned}
\end{equation}
To check these combinations for general kinematics, we differentiate them and use the relations already obtained from finite integrals.
For instance, the original DEs give
\begin{equation*}
    \dif R_8=-2\left(M_8^{(-2)}+\tfrac14 M_5^{(-1)}\right)\dif\log x_4 \, .
\end{equation*}
The bracket vanishes by one of the earlier relations.
Similarly, $M_{14}^{(0)}=M_5^{(0)}$ gives $\dif R_{14}=0$.
Collecting the four differentials, we find
\begin{equation}
    \dif R_1=\dif R_8=\dif R_{14}=0 \, ,\qquad
    \dif R_{16}=\tfrac12 R_1\,\dif\log\frac{x_2}{x_4} \, .
\end{equation}
The first three combinations are therefore constant and vanish at $P$ by Eq.~\eqref{eq:pb_lower_boundary}.
With $R_1=0$ the last equation gives $\dif R_{16}=0$, and $R_{16}(P)=0$ fixes the remaining constant.

Eliminating $M_{1}^{(-1)}$, $M_{8}^{(-1)}$, $M_{14}^{(1)}$ and $M_{16}^{(-2)}$ leaves 114 MCs.
After undoing the normalization factors we check algebraically that both calculations give the same space of relations among the scalar coefficients.
Thus, given the leading Laurent orders, finite integrals and differentiation supply $117+10=127$ of the 131 relations.
The additional IBP reductions allow us to restrict the boundary calculation to 14 coefficients through weight three.
To solve the DEs we still need boundary values for all 114 MCs, for which we can reuse the numerical data at $P$.

\paragraph*{Canonical differential equations.}
The reduced system $\dif\vec{\mathcal{C}}=\mathcal{A}\vec{\mathcal{C}}$ is strictly upper triangular.
The last four components are constant Laurent coefficients of $M_1$.
Extending the expansion of $\epsilon^2 M_1$ in Eq.~\eqref{eq:pb_lower_boundary} by one order, we obtain
\begin{equation}\label{eq:pb_constant_rows}
    \begin{aligned}
        \mathcal{C}_{111}&=M_1^{(2)}=-\tfrac{57}{4}\zeta_4 \, , &
        \mathcal{C}_{112}&=M_1^{(1)}=-\tfrac{32}{3}\zeta_3 \, ,\\
        \mathcal{C}_{113}&=M_1^{(0)}=-\zeta_2 \, , &
        \mathcal{C}_{114}&=M_1^{(-2)}=1 \, .
    \end{aligned}
\end{equation}
Working upwards from these four constant rows, we first encounter $\mathcal C_{110}=M_2^{(-1)}$. Its equation is already in $\dif\log$ form,
\begin{equation}\label{eq:pb_first_row}
    \dif \mathcal{C}_{110}=-2\mathcal{C}_{114}\,\dif\log x_2 \, .
\end{equation}
Since $\mathcal{C}_{114}=1$ and $M_2^{(-1)}(P)=0$, we obtain $M_2^{(-1)}=-2\log x_2$.

Proceeding upwards, we treat the off-diagonal entries recursively as in Section~\ref{subsec:off_diagonal}.
At each step we decompose a single closed one-form into an exact differential and logarithmic terms.
It suffices to integrate in one variable at a time and check the resulting decomposition in all four variables.
Adding a linear combination of lower rows removes the exact differential.

We fix the weights of the constant components from their values at $P$.
For each nonconstant row we check that all components entering its differential have a common weight $w$ and assign weight $w+1$ to the row.
We then check that its boundary value has the assigned weight.
Ordering the rows by decreasing weight gives the canonical basis $\vec{g}=X\vec{\mathcal{C}}$, with $57,37,15,4,1$ components at weights $4,3,2,1,0$, respectively.
For example, Eq.~\eqref{eq:pb_first_row} gives $g_{113}=\mathcal{C}_{110}$.
We obtain the strictly upper-triangular system
\begin{equation}\label{eq:pb_canonical}
    \dif\vec{g} = \sum_{a=1}^{23} C_a\,\dif\log W_a\,\vec{g} \, .
\end{equation}
We verify $\dif X+X\mathcal{A}=\sum_a C_a X\,\dif\log W_a$ exactly, using $2r\,\dif r=\dif\Delta$.

The first 17 letters are rational,
\begin{equation}\label{eq:pb_rational_letters}
\begin{aligned}
 (W_1,\ldots,W_7)&=(x_1,x_2,x_3,x_4,x_1+x_2,x_3+x_4,1+x_4) \, ,\\
 (W_8,\ldots,W_{12})&=(x_1-x_3-x_4,x_2-x_4-1,x_3-x_1-1,\\
 &\qquad x_4-x_1-x_2,1-x_2-x_3) \, ,\\
 (W_{13},\ldots,W_{17})&=(x_1-x_3,x_2-x_4,x_3-1,x_4-x_1,1-x_2) \, .
\end{aligned}
\end{equation}
For the remaining six letters we use cyclic indices $x_{i+5}=x_i$ with $x_5=1$ and write
\begin{equation}\label{eq:pb_algebraic_letters}
\begin{aligned}
 b_i&=x_i x_{i+1}-x_{i+1}x_{i+2}+x_{i+2}x_{i+3}-x_{i+3}x_{i+4}-x_{i+4}x_i \, ,\\
 W_{17+i}&=\frac{b_i-r}{b_i+r}\quad (i=1,\ldots,5) \, ,\qquad W_{23}=r \, .
\end{aligned}
\end{equation}

\paragraph*{Boundary conditions and solution.}
For the reduction we could leave the constants in Eq.~\eqref{eq:boundary_constants} unspecified.
To give an analytic solution of Eq.~\eqref{eq:pb_canonical} we now determine the full boundary vector $\vec{g}(P)$, with $r(P)=+\sqrt5$.
Let $D_N$ be the diagonal matrix of the factors $N_i$ in the order of the MCs, so that $X D_N$ maps the scalar Laurent coefficients to $\vec{g}$.
Under $r\to-r$, 109 rows of $X D_N$ are even and five are odd.
For the even rows we reconstruct the boundary values from high-precision \texttt{AMFlow} data using constants of the corresponding weight.
Since some $N_i$ vanish at $P$, we simplify the product $X D_N$ before evaluating it at $P$.
The 56 even entries below weight four are zero or rational multiples of $1$, $\zeta_2$ or $\zeta_3$.
These entries alone suffice to determine the five odd boundary values by regularity at $\Delta=0$.

We follow the path $(1,z,1,z)$ from $P$ to $Q=(1,i/2,1,i/2)$.
On this path $\Delta=1+4z^2$ vanishes at $Q$.
As explained in Appendix~\ref{app:pb_boundary}, the scalar Laurent coefficients on the chosen branch are analytic in $r^2$ near $Q$.
An odd row of $X D_N$ then gives a Laurent series in odd powers of $r$.
Since the strictly upper-triangular $\dif\log$ system permits at most logarithmic singularities, negative powers are excluded.
Thus $g_i(Q)=0$ for each odd row, and integration gives
\begin{equation}\label{eq:pb_integral}
    g_i(P)=-\int_P^Q\sum_{a,j}(C_a)_{ij}\,g_j\,\dif\log W_a \, ,
    \qquad i\in\{10,12,14,16,61\} \, .
\end{equation}
By the weight grading in Eq.~\eqref{eq:pb_canonical}, the integral for $g_{61}(P)$ involves only weight-two functions.
Once this weight-three boundary value is known, we can integrate all weight-three rows and use them to determine the four odd values of weight four.

In Appendix~\ref{app:pb_boundary} we evaluate these integrals numerically to high precision and identify the five boundary values in terms of classical polylogarithms.
For these five entries the calculation by regularity provides an independent check of the \texttt{AMFlow} values, and we find agreement within the available numerical precision.
With the boundary vector fixed, Eq.~\eqref{eq:pb_canonical} gives all 114 MCs in terms of iterated integrals of weight at most four over the 23 letters above.
We have checked that the four weight-four odd boundary values agree with the published results for the planar pentabox~\cite{Gehrmann:2015bfy,Gehrmann:2018yef}.

\subsection{Three-loop non-planar three-point family}
\label{subsec:44}

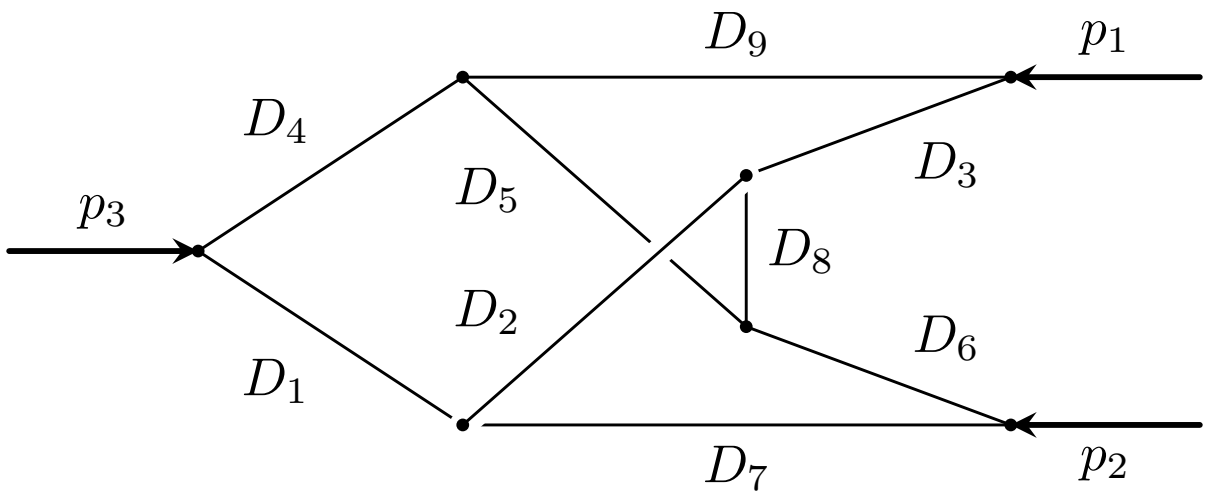
\begin{figure}[htbp]
\centering
\begin{tikzpicture}[
    x=1.25cm,
    y=1.0cm,
    line cap=round,
    line join=round,
    every node/.style={font=\small},
    massless/.style={line width=0.55pt},
    external/.style={->,>=stealth,line width=1.1pt}
]
\coordinate (vp3)  at (-2.1, 0);
\coordinate (v459) at (-0.7, 1.15);
\coordinate (v127) at (-0.7, -1.15);
\coordinate (v238) at (0.8, 0.5);
\coordinate (v568) at (0.8, -0.5);
\coordinate (vp1)  at (2.2, 1.15);
\coordinate (vp2)  at (2.2, -1.15);

\draw[massless] (vp3)  -- node[above left]  {$D_4$} (v459);
\draw[massless] (vp3)  -- node[below left]  {$D_1$} (v127);
\draw[massless] (v459) -- node[above]       {$D_9$} (vp1);
\draw[massless] (v127) -- node[below]       {$D_7$} (vp2);
\draw[massless] (v238) -- node[right]       {$D_8$} (v568);
\draw[massless] (v238) --
    node[pos=0.55,below right] {$D_3$} (vp1);
\draw[massless] (v568) --
    node[pos=0.55,above right] {$D_6$} (vp2);

\draw[massless] (v459) --
    node[pos=0.28,below left] {$D_5$} (v568);
\draw[white,line width=5pt] (v127) -- (v238);
\draw[massless] (v127) --
    node[pos=0.28,above left] {$D_2$} (v238);

\draw[external] (-3.1, 0) -- node[above] {$p_3$} (vp3);
\draw[external] (3.2, 1.15) -- node[above] {$p_1$} (vp1);
\draw[external] (3.2, -1.15) -- node[below] {$p_2$} (vp2);

\foreach \v in {vp3,v459,v127,v238,v568,vp1,vp2}
    \fill (\v) circle (1.2pt);
\end{tikzpicture}
\caption{The three-loop non-planar three-point topology (NP-TC2).
All internal lines are massless, and the external virtualities are $p_1^2=p_2^2=1$ and $p_3^2=s$.}
\label{fig:np_tc2}
\end{figure}

We consider the non-planar three-loop vertex in Fig.~\ref{fig:np_tc2}.
All internal propagators are massless, and two external legs have equal virtuality $p_1^2=p_2^2=1$.
We take $s=p_3^2=(p_1+p_2)^2$ as the kinematic variable.

The MIs in this family can have logarithmic singularities at $s=0$.
We use the constant terms of their asymptotic expansions both to reduce the DEs and to fix the integration constants of the canonical system.

We define
\begin{equation}\label{eq:np_F}
    F[a_1,\ldots,a_{12}] =
    e^{3(\gamma_E - i\pi)\epsilon}
    \prod_{l=1}^3 \left( \int \frac{\dif^d k_l}{i \pi^{d/2}} \right)
    \prod_{j=1}^{12} \frac{1}{(D_j + i0)^{a_j}} \, ,
\end{equation}
with propagators and ISPs
\begin{equation}
    \begin{aligned}
        D_1 &= k_1^2, &
        D_2 &= k_2^2, &
        D_3 &= k_3^2, \\
        D_4 &= (k_1-p_1-p_2)^2, &
        D_5 &= (k_1-k_3-p_2)^2, &
        D_6 &= (k_1-k_2-p_2)^2, \\
        D_7 &= (k_1-k_2)^2, &
        D_8 &= (k_2-k_3)^2, &
        D_9 &= (k_3-p_1)^2, \\
        D_{10} &= (k_1-p_1)^2, &
        D_{11} &= (k_2-p_1)^2, &
        D_{12} &= (k_3-p_2)^2 \, .
    \end{aligned}
\end{equation}

The nine propagators $D_1,\ldots,D_9$ form a subset of the auxiliary topology $C_3$ introduced in Ref.~\cite{Pikelner:2021goo} to study three-loop vertex integrals at the symmetric point.
At that point, the only independent MI assigned to $C_3$ in that work factorizes into lower-loop integrals.
The analysis did not address the differential equations for $C_3$ at general $s$.
Direct integration in Feynman parameters has also yielded results for selected scalar integrals with unit propagator powers~\cite{Panzer:2014gra}.

\paragraph*{Choice of MIs and target integrals.}
We compute the 20 top-sector integrals with unit propagator powers and numerator rank at most three through $\epsilon^0$,
\begin{equation}
    F[1,1,1,1,1,1,1,1,1,-r_1,-r_2,-r_3] \, ,
    \qquad r_i\geq 0 \, ,\quad r_1+r_2+r_3\leq 3 \, .
\end{equation}
We choose 60 MIs $M_i$ in 33 sectors, with at most four MIs per sector.
Their definitions, including all prefactors, are given in the ancillary files.
In 29 sectors we construct $\dif\log$ integrands for 51 MIs, putting the corresponding maximal-cut DEs in $\epsilon$-form.
For the remaining nine MIs we did not find such a basis, but the four corresponding diagonal blocks are already strictly upper triangular at $\epsilon=0$.
To rationalize the square root $R$ in the MI definitions, we set
\begin{equation}
    s=-\frac{4x^2}{1-x^2} \, ,\qquad R^2=s(s-4) \, ,\qquad R=-\frac{4x}{1-x^2} \, .
\end{equation}
For $s<0$ we choose $0<x<1$, so that $R<0$ and the boundary $s=0$ corresponds to $x=0$.

\paragraph*{Boundary conditions at $s=0$.}
The expansion of $M_i^{(k)}$ near $s=0$ can contain powers of $L=\log(s+i0)$.
We take the coefficient of $s^0 L^0$ as the boundary datum and denote it by $\Pi_C M_i^{(k)}$.
For instance, the terms of order $s^0$ in $M_{24}^{(-3)}$ are $4L-8$, giving $\Pi_C M_{24}^{(-3)}=-8$.
We compute these constants by expansion by regions in Appendix~\ref{app:np_boundary}.
Both hard and soft regions contribute, since expanding the factors $(s+i0)^{-r\epsilon}$ from soft loop momenta also gives terms independent of $L$.
For 40 of the 60 MIs all required constant terms vanish.
For the other 20 we evaluate the propagator integrals and express the boundary data through weight six as rational linear combinations of
\begin{equation}\label{eq:np_periods}
    1,\quad \zeta_2,\quad \zeta_3,\quad \zeta_4,\quad \zeta_2\zeta_3,\quad
    \zeta_5,\quad \zeta_6,\quad \zeta_3^2 \, .
\end{equation}

\paragraph*{Determination of the Laurent orders.}
At three loops we allow for poles up to $1/\epsilon^6$ in the scalar integrals entering our MI definitions.
Taking into account the explicit powers of $\epsilon$ in the prefactors as in Eq.~\eqref{eq:mi_pole_bound}, we obtain lower bounds of $-6,-7,-8,-9$ for $32,23,4,1$ MIs, respectively.
For instance, $M_8$ contains the term $s\,F[2,0,2,1,0,1,1,1,1,0,0,0]/\epsilon^3$.
Allowing for a sixth-order pole of the scalar integral, we start the expansion of $M_8$ at $\epsilon^{-9}$.

The IBP reductions of the targets fix the upper orders.
Let $T_{ai}$ be the coefficient of $M_i$ in the reduction of target $a$.
To obtain all finite parts we need $M_i$ through order $u_i=-\min_a\nu(T_{ai})$.
The orders $u_i=-1,0,1,2,3$ occur for $5,20,16,15,4$ MIs, respectively.
Combining the upper and lower bounds gives 507 initial quasi-MCs.

\paragraph*{Reduction to 79 MCs.}
As for the pentabox, we group together coefficients at the same order relative to $u_i$.
Writing $k=u_i+n$, we have $n=0$ for the highest order of each MI.
In the DEs $\partial_x\vec{M}=A\vec{M}$ we find $\nu(A_{ij})\geq u_i-u_j$.
A term proportional to $\epsilon^r$ in $A_{ij}$ therefore couples $M_i^{(u_i+n)}$ to $M_j^{(u_j+m)}$ with $m=n+u_i-u_j-r\leq n$.
For $m=n$ the same permutation makes the coefficient matrix strictly upper triangular at each order.

The seven orders $-6\leq n\leq 0$ account for $7\times 60=420$ coefficients.
Since differentiation cannot increase $n$, the other $507-420=87$ coefficients with $n<-6$ form a closed subsystem.
Their constant terms at $s=0$ all vanish by Appendix~\ref{app:np_boundary}.
The last component is constant and hence zero.
Working upwards through the triangular equations shows that all 87 vanish identically.
The remaining vector $\vec{\mathcal{Q}}$ has entries
\begin{equation}\label{eq:np_shift}
    M_i^{(u_i+n)} \, ,\qquad i=1,\ldots,60 \, ,\qquad -6\leq n\leq 0 \, .
\end{equation}
Ordering these entries by decreasing $n$ and using the same permutation at each order gives a strictly upper-triangular system $\partial_x \vec{\mathcal{Q}}=\mathcal{A}\vec{\mathcal{Q}}$.

We apply Eq.~\eqref{eq:asymptotic_recursion} directly at $x=0$ with $\lambda=x$ and
\begin{equation}
    L=2L_x-\log(1-x^2) \, , \qquad
    L_x=\log x+\log 2+\frac{i\pi}{2} \, .
\end{equation}
Since $s$ is even and $R$ is odd in $x$, the odd parts of the MIs contribute only odd powers of $x$.
The even parts have no negative powers of $s$, so $\vec{q}_{0,0}=\Pi_C\vec{\mathcal{Q}}$.

For each remaining component with zero constant term we have to check whether its DE generates powers of $x$ or $L_x$.
We find 175 components for which every computed term vanishes separately for each constant in Eq.~\eqref{eq:np_periods}.
Setting their derivatives to zero gives 91 more independent relations and leaves $420-175-91=154$ components.

To see how many further relations involve cancellations between components, we apply the polynomial ansatz~\eqref{eq:local_relation_ansatz} to the same 420 coefficients.
For each $x^k\mathcal{Q}_j$ with $0\leq k\leq D$ we form a column of series coefficients, separating powers of $x$, logarithms and constants.
The counts in Table~\ref{tab:np_closure} thus include the 175 vanishing components.
For example, $\dif M_{53}^{(-4)}=-M_{60}^{(-3)}\dif s/3$ together with $\Pi_C M_{53}^{(-4)}=M_{60}^{(-3)}=1$ gives $M_{53}^{(-4)}=1-s/3$, or
\begin{equation}
    3(1-x^2)M_{53}^{(-4)}-(3+x^2)M_{60}^{(-3)}=0 \, .
\end{equation}

\begin{table}[htbp]
\centering
\begin{tabular}{crrr}
\hline
Degree $D$ & Relations before closure & Relations after closure & Remaining coefficients \\
\hline
0 & 300 & 334 & 86 \\
1 & 310 & 337 & 83 \\
2 & 332 & 341 & 79 \\
3 & 341 & 341 & 79 \\
\hline
\end{tabular}
\caption{Relations among the 420 quasi-MCs of the three-loop vertex.
Each row starts after the elimination of the first 87 vanishing coefficients and counts independent relations over $\mathbb Q(x)$.}
\label{tab:np_closure}
\end{table}

Table~\ref{tab:np_closure} shows how differentiation reduces the degree needed in the ansatz.
As a check, we reproduce these ranks modulo $10000019$ using the expansion through $x^{80}$ and keeping powers of $L_x$ up to six.
At degree two we find 332 independent relations, and a single round of differentiation adds nine more.
The cubic ansatz gives all 341 relations directly.
Of these, $341-(175+91)=75$ are independent of the zero relations and their differential consequences.
Together with the first 87 eliminations, we obtain $87+341=428$ independent relations among the 507 initial quasi-MCs, leaving 79 MCs.
Following Section~\ref{sec:mc_equations}, we verify that the reduced solution satisfies the original DEs and reproduces all 420 constant terms at $s=0$.

\paragraph*{Canonical differential equations and solution.}
The reduced system $\partial_x \vec{\mathcal{C}}=\mathcal{B}\vec{\mathcal{C}}$ is strictly upper triangular.
Removing the exact differentials as in Section~\ref{subsec:off_diagonal} gives a uniform-weight basis $\vec{g}=X(x)\vec{\mathcal{C}}$ with rational $X(x)$ and just three letters,
\begin{equation}\label{eq:np_dlog}
    \dif\vec{g}=\sum_{a=0,\pm1} C_a\,\dif\log(x-a)\,\vec{g} \, .
\end{equation}
The multiplicities at weights zero through six are $1,1,3,6,12,24,32$.
Each residue raises the weight by one, so all products of seven residues vanish.

We apply $X$ to the local series for the MCs and extract the constant terms $\vec{g}_0=\Pi_C\vec{g}$.
At order $x^0$ only the letter $x$ contributes to $x\,\partial_x\vec{g}$.
The equation $\partial_{L_x}\vec{g}=C_0\vec{g}$ at this order gives $e^{L_x C_0}\vec{g}_0$.
Writing $L_x=\log x+\log 2+i\pi/2$ and taking the term independent of $\log x$ gives the regularized boundary vector $e^{(\log 2+i\pi/2)C_0}\vec{g}_0$.
Since the only letters are $x$, $1-x$ and $1+x$, integrating Eq.~\eqref{eq:np_dlog} from $x=0$ gives harmonic polylogarithms (HPLs) of weight at most six~\cite{Remiddi:1999ew}.
We use the standard HPL convention~\cite{Maitre:2005uu} in which $H_1(x)=-\log(1-x)$.

Inverting the basis transformation and substituting the reduction rules gives all 20 targets through $\epsilon^0$.
Our results for the scalar integrals corresponding to $\Delta_{3,2}$, $\Delta_{3,5}$ and $\Delta_{3,22}$ agree with those of Ref.~\cite{Panzer:2014gra}.

\section{Conclusion}
\label{sec:5}

In this paper we have shown how to construct canonical DEs directly for the Laurent coefficients of the MIs needed in a given calculation.
The fact that a scattering amplitude requires only finitely many terms in the $\epsilon$-expansion of each MI allows us to simplify the construction of a canonical basis.

An important observation is that the boundary conditions needed to fix the integration constants can already be used to uncover relations among the Laurent coefficients before solving the DEs.
For this purpose it can suffice to know rational relations among the boundary values, which we can determine numerically even before we know the alphabet of the canonical DEs.
In all four examples we obtained the reductions in Table~\ref{tab:mc_examples} from the DEs and boundary conditions alone, starting from the general pole bound~\eqref{eq:mi_pole_bound}.
Additional information on the singularity structure of the integrals, when available, can considerably reduce the amount of boundary data needed at this stage.

The advantage of working with MCs goes beyond the reduction in the number of equations.
A change of basis for the MIs at generic $d$ induces a change of basis for their Laurent coefficients in which the same matrices recur at every order in $\epsilon$.
There is no need to impose this restriction when constructing canonical DEs for the MCs.
We are free to combine coefficients from different Laurent orders and to choose the linear combinations independently at each order.
In particular, if we have found a canonical basis on the maximal cut of each sector, the DEs for the Laurent coefficients are already strictly upper triangular.
We can then deal directly with the couplings to lower sectors without having to determine the lower-sector contributions to a canonical basis of MIs.

Even partial information from maximal cuts can simplify the coupled blocks that remain after the reduction to MCs.
For MPL families we have used differential Galois theory to derive sufficient conditions under which these blocks can be split by a rational transformation.
Of particular interest for multi-scale problems is that the same transformation splits the block in all kinematic variables simultaneously.
Once the system is strictly upper triangular, we can determine the remaining change of basis and the letters of the canonical DEs together by separating exact differentials from logarithmic ones.
In this way we obtained canonical DEs for all four families without constructing a canonical basis of MIs at generic $d$.

The systematic nature of our approach makes it well suited for automation.
Work is in progress to incorporate both the reduction to MCs and the construction of canonical DEs into an automated framework.
It would also be interesting to extend our approach to integral families involving elliptic curves or K3 surfaces.
The reduction to MCs does not rely on the assumption that the integrals can be expressed in terms of MPLs.
For the construction of a canonical basis, we expect that the essential modification will be to allow the corresponding periods to enter the linear transformation of the MCs.

\vspace{3ex}

\acknowledgments{This work was supported in part by the National Natural Science Foundation of China under Grant No. 12535003, 12375097, 12547104, and the Fundamental Research Funds for the Central Universities.
Large language models were used to assist in developing the programs and revising the manuscript.
The authors take full responsibility for the scientific content of this work.
}

\vspace{3ex}

\appendix
\section{Odd boundary values for the planar pentabox}
\label{app:pb_boundary}

To evaluate Eq.~\eqref{eq:pb_integral} on the path $(1,z,1,z)$, we rationalize $r=\sqrt{1+4z^2}$ by setting
\begin{equation}\label{eq:pb_path_parameter}
    z=\frac{u}{1-u^2} \, ,\qquad r=\frac{1+u^2}{1-u^2} \, ,\qquad
    u=q+(i-q)t \, ,\qquad q=\frac{\sqrt5-1}{2} \, .
\end{equation}
At the starting point $P$, the conditions $z=1$ and $r=+\sqrt5$ select the root $u=q$ of $u^2+u-1=0$.
As $t$ runs from 0 to 1, $z$ goes from 1 to $i/2$ through the first quadrant and $r$ goes from $\sqrt5$ to zero.
Up to an overall sign, the second Symanzik polynomial is a linear combination of $1$ and $z$ with non-negative Feynman-parameter coefficients.
These terms cannot cancel in the interior of the integration region, even at $Q$.
The scalar Laurent coefficients are therefore regular in $z$ near $Q$ and hence analytic in $r^2$, since $1+4z^2$ has a simple zero at $z=i/2$.

The letters $W_{13},W_{14},W_{15}$ vanish identically along the path.
We take the limit of parallel paths on which the corresponding differences are nonzero constants, so their logarithmic differentials vanish.
We also check that $C_a\vec{g}(P)=0$ for $13\leq a\leq17$.
The remaining logarithmic differentials have poles at $u=0,\pm1,\pm q,\pm q^{-1},\pm i$.
We integrate the restricted equations by matching local Taylor series through order 420 with 180 digits of working precision.

The poles of the integration kernels and the starting point $u=q$ suggest which transcendental constants may appear in the boundary values.
For example, the letter $1-z$ factorizes as
\begin{equation}
    1-z=\frac{1-u-u^2}{1-u^2}=\frac{(q-u)(u+q^{-1})}{1-u^2} \, .
\end{equation}
At $u=q$ the second factor in the numerator is $q+q^{-1}=\sqrt5$.
Such analyses motivate logarithms and polylogarithms with arguments containing factors of $q$ and $\sqrt{5}$. In particular, at weight one we consider the logarithms
\begin{equation}
    L_q=\log q \, ,\qquad L_5=\log\sqrt5 \, .
\end{equation}
For the classical polylogarithms we choose real arguments $x$ for which both $|x|$ and $1-x$ are products of integer powers of $q$ and $\sqrt5$.
Using integer-relation searches at 103 digits, we find at weight three
\begin{equation}\label{eq:pb_g61}
    g_{61}(P)=\frac{21}{5}\zeta_3-\frac{24}{5}\zeta_2 L_q
          -14L_q^3-42\operatorname{Li}_3(q) \, .
\end{equation}
At weight four we find $g_{12}(P)=g_{14}(P)=g_{16}(P)$ with
\begin{align}
g_{10}(P)={}&-35\left[\operatorname{Li}_4\left(-\frac{q^2}{\sqrt5}\right)+\operatorname{Li}_4(q^2\sqrt5)\right]
             +70\left[\operatorname{Li}_4\left(\frac{q}{\sqrt5}\right)-\operatorname{Li}_4\left(\frac{1}{q\sqrt5}\right)\right] \notag\\
 &-105\operatorname{Li}_4(-q^2)-\frac{2255}{16}\operatorname{Li}_4(q^2)-15\zeta_2\operatorname{Li}_2(-q^2)+\frac{117}{4}\zeta_4 \notag\\
 &-\frac{1685}{16} L_q^4-\frac{350}{3} L_q^3 L_5-35 L_q^2 L_5^2-\frac{35}{3} L_q L_5^3-\frac{35}{24} L_5^4 \notag\\
 &+\zeta_2\left(\frac{363}{4} L_q^2+110 L_q L_5+\frac{49}{2} L_5^2\right) \, ,\label{eq:pb_g10}\\
g_{16}(P)={}&2g_{10}(P)-\frac{81}{4}\zeta_4-\frac{27}{2}\zeta_2 L_q^2
           +\frac{45}{8}L_q^4+\frac{135}{8}\operatorname{Li}_4(q^2) \, .\label{eq:pb_g16}
\end{align}

\section{Boundary constants for the three-loop vertex}
\label{app:np_boundary}

We compute the boundary data $\Pi_C M_i^{(k)}$ of Section~\ref{subsec:44} by expanding the MIs for small $p_3^2/p_1^2$ in the Euclidean region and analytically continuing to $L=\log(s+i0)$.

\paragraph*{Constant terms from hard and soft regions.}
A region with $r$ independent soft loop momenta contributes a factor $(s+i0)^{-r\epsilon}=e^{-r\epsilon L}$.
After extracting this factor and including the MI prefactors, we denote the sum of the terms of order $s^0$ from all regions with the same $r$ by $f_{i,r}(\epsilon)$.
As for the MIs, we denote the coefficient of $\epsilon^k$ in the Laurent expansion of $f_{i,r}(\epsilon)$ by $f_{i,r}^{(k)}$.
Since the term independent of $L$ in each exponential is unity, the hard and soft regions enter the constant term with equal weight,
\begin{equation}\label{eq:np_ct}
    \Pi_C M_i^{(k)} = \sum_{r=0}^3 f_{i,r}^{(k)} \, .
\end{equation}
For example, the hard and fully soft contributions to $M_{24}$ are
\begin{equation}
    f_{24,0}(\epsilon)=\frac{4}{3\epsilon^4}+\mathcal{O}(\epsilon^{-2}) \, ,\qquad
    f_{24,3}(\epsilon)=-\frac{4}{3\epsilon^4}-\frac{8}{\epsilon^3}+\mathcal{O}(\epsilon^{-2}) \, .
\end{equation}
The fourth-order poles cancel in the sum.
Expanding $e^{-3\epsilon L}$ gives $4L-8$ at order $s^0$ in $M_{24}^{(-3)}$, so $\Pi_C M_{24}^{(-3)}=-8$.

\paragraph*{Expansion in Feynman parameters.}
With $a=\sum_j a_j$ and the Symanzik polynomials $\mathcal{U},\mathcal{F}$ in units of $p_1^2=1$, the parametric integrand of Eq.~\eqref{eq:np_F} is
\begin{equation}
    e^{3\gamma_E\epsilon}\Gamma(a-6+3\epsilon)
    \prod_{a_j>0}\frac{\alpha_j^{a_j}}{\Gamma(a_j)}
    \left.
    \left(\prod_{a_j<0}(-\partial_{\alpha_j})^{-a_j}\right)
    \mathcal{U}^{a-8+4\epsilon}\mathcal{F}^{6-a-3\epsilon}
    \right|_{\alpha_j=0\, (a_j\leq 0)} \, .
\end{equation}
We differentiate before setting the auxiliary parameters to zero, fix one positive parameter to unity and integrate the others with measure $\dif\log\alpha_j$.

The lower facets of the Newton polytope of $\mathcal{U}+\mathcal{F}$ in the parameters and $s$ determine the region scalings~\cite{Pak:2010pt,Semenova:2018cwy}.
In the hard region, setting $p_2=-p_1$ reduces the integrals to massless propagator integrals with external momentum $p_1$.
We use $D_4=D_1$ and $D_{12}=2D_3+2-D_9$ to simplify the integrands before integration.

\paragraph*{Vanishing constant terms.}
Thirty MIs are odd in $R$, as are parts of $M_2,M_3,M_{15}$.
Since $R=-4x/(1-x^2)$ and $s=-4x^2/(1-x^2)$, these contributions contain only odd powers of $x$ and drop out of the projection $\Pi_C$.
For the even parts of $M_2,M_3$ and for $M_9,M_{13},M_{14}$, an explicit factor of $s$ raises the leading power in every region to at least $s^1$ after extracting $e^{-r\epsilon L}$.
For $M_{21},M_{31},M_{34},M_{37}$ the $s^0$ terms cancel in the combined integrand of each region.
For $M_{41}$ the two leading terms with $k_1,k_2$ soft have opposite coefficients and are interchanged by $k_2\mapsto k_1-k_2$.
This accounts for all 40 MIs with vanishing constant terms.

\paragraph*{Direct evaluation of the region integrals.}
If both region polynomials depend on $\alpha,\beta$ only through $\alpha+\beta$, we set $(\alpha,\beta)=(tz,t(1-z))$.
If both have the form $(\alpha+\beta)C+\alpha\beta D$ with $C,D$ independent of $\alpha,\beta$, we set $(\alpha,\beta)=(t/(1-z),t/z)$.
In both cases the $z$ integral gives an Euler beta function.

Beta integrals suffice for 15 of the remaining 20 MIs.
For example, we obtain
\begin{equation}
    M_{60}=\frac{e^{3\gamma_E\epsilon}(1+\epsilon)\Gamma(1-\epsilon)^4\Gamma(1+3\epsilon)}
    {\epsilon^3\Gamma(1-4\epsilon)} \, ,\qquad
    M_{59}=e^{-3\epsilon L}M_{60} \, .
\end{equation}
For $M_5,M_8,M_{11},M_{15},M_{24}$ we obtain 49 projective integrals after expanding the numerators into monomials and performing the elementary integrations.
We subtract endpoint divergences with \texttt{SubTropica}~\cite{Giroux:2026tgd}, expand in $\epsilon$ to the orders required by the prefactors and integrate the finite coefficients with \texttt{HyperFLINT}.
This also reproduces all beta integrals through the required orders.
No IBP reduction of the region integrals is needed.

For example, the hard contribution to $M_5$ contains the integral with denominator $D_1D_2D_3D_5D_6D_7D_8D_9$ and prefactor $1/(2\epsilon)-1$.
Since $u_5=-1$, we need only its four-dimensional value, $20\zeta_5$, which contributes $10\zeta_5$ to $\Pi_C M_5^{(-1)}$.

\paragraph*{Boundary data for the DEs.}
Summing the regions gives $\Pi_C M_i^{(u_i+n)}=0$ for all 87 quasi-MCs with relative order $n<-6$.
The bound is saturated by $M_{60}$, for which $u_{60}=3$ and $\Pi_C M_{60}^{(-3)}=1$.
Of the 420 entries of $\vec{\mathcal{Q}}$ in Eq.~\eqref{eq:np_shift}, 117 have nonzero constant terms, all in the basis of Eq.~\eqref{eq:np_periods}.

To use these results in the recursion at $x=0$, we recall that $L=2L_x-\log(1-x^2)$.
The even parts of the MIs have no negative powers of $s$, so the $\mathcal{O}(x^2)$ correction to $2L_x$ cannot contribute at order $x^0$.
Together with the parity of the odd parts, this gives
\begin{equation}
    \vec{q}_{0,0} = \Pi_C\vec{\mathcal{Q}} \, .
\end{equation}
As a check, we also expand the factors $e^{-r\epsilon L}$ and find that the coefficients of $s^0L^\ell$ for $1\leq\ell\leq 6$ agree with those reconstructed from the canonical DEs.

\bibliographystyle{JHEP.bst}
\bibliography{references_inspire.bib}

\end{document}